# SIGNATURE-STYLE

*Danny Friedmann**

* © 2026 Dr. Danny Friedmann, Professor of Law (with tenure), J.D. Faculty at Peking University School of Transnational University, Shenzhen, China. The Author thanks the editors of the *AIPLA Q.J.* for their superb work.

*SPREZZATURA*,[1] A TERM COINED IN 1528, IS THE ART OF MAKING ART LOOK UNFORCED, WHICH IS A VIRTUE FOR HUMANS AND A VICE FOR MACHINES.

“MINDS FAVORED BY NATURE, FIND HERE THE WAY TO BECOME ORIGINALS.” -JOHANN JOACHIM WINCKELMANN[2]

# I. INTRODUCTION

Generative AI systems are trained on the individualized expressive patterns that well-known artists develop across their bodies of work—what this Article terms signature-styles.[3] When a user prompts an image generator to produce a work “in the style of” a named artist, the system generates a surrogate-style: a stylistic simulation lacking any connection to human lived experience,[4] judgment, or creative history. The large-scale production of surrogate-styles enables market substitution for human authorship,[5] impairing artists’ ability to commercialize their signature-styles and undermining copyright’s incentive structure for creative production.

---

[1] BALDASSARE CASTIGLIONE, THE BOOK OF THE COURTIER bk. I, ch. 26, at 43–44 (Charles S. Singleton & Edgar de N. Mayhew trans., 1959) (contrasting *affettazione* with *sprezzatura*, insisting that true excellence lies in concealing art with art - “*usar in ogni cosa una certa sprezzatura*”).

[2] JOHANN JOACHIM WINCKELMANN, REFLECTIONS ON IMITATION OF THE GREEK WORKS OF PAINTING AND SCULPTURE 23 (Elfriede Heyer & Roger C. Norton trans., Open Court 1987) (“Minds favoured by Nature, / Quibus Arte benigna, / Et meliore luto, finxit præcordia Titan, / find here the way to become originals.”) (quoting Juvenal, Satires XIV 34–35: “For whom Prometheus has made hearts with greater skill and better substance.”).

[3] U.S. COPYRIGHT OFF., COPYRIGHT AND ARTIFICIAL INTELLIGENCE, PART 3: GENERATIVE AI TRAINING 65, 73 (May 2025) [hereinafter GENERATIVE AI TRAINING] (stating that AI models can generate “material stylistically similar to works in their training data” and discussing stylistic elements that “recur throughout a body of work.”); *See* U.S. COPYRIGHT OFF., COPYRIGHT AND ARTIFICIAL INTELLIGENCE PART 1: DIGITAL REPLICAS 55 (July 2024) [hereinafter DIGITAL REPLICAS] (pointing to “the use of an artist’s own works to train AI systems to produce material imitating their style”).

[4] “I had a thousand lives and I only took one.” Nooteboom wrote this poem originally in Dutch. *See* Cees Nooteboom, *Getijde*, 136 DE GIDS 176, 177 https://www.dbnl.org/tekst/_gid001197301_01/_gid001197301_01_0021.php [https://perma.cc/2R3B-PCL8]. In the same vein, artists could have taken many creative decisions, but they choose only certain decisions that resulted in one work. By extension, this can be said of the signature-style that can be found in the total body of work of the artist.

Existing legal doctrines—including merger, moral rights under the Visual Artists Rights Act, “look and feel” analysis, trademark law, unfair competition, and plagiarism—fail to provide an effective response. Yet their partial insights help define the contours of a coherent solution.

This Article argues that the central legal problem is not copying of individual works, but expressive substitution at scale arising from the continuous process linking AI training inputs to generated outputs.

Accordingly, this Article proposes a regulatory framework that preserves copyright’s foundational limits while governing certain forms of AI training as a regulated use. Rather than recognizing a property right in artistic style or prohibiting imitation, the framework relies on opt-in or statutory licensing, transparency obligations, and tiered remedies to reconcile technological innovation with the protection of human original expressive authorship.

Artists in periods defined by dexterous skill,[6] competed in an artistic marketplace structured by reciprocal risk. Creators risked livelihood and reputation, while patrons risked capital and prestige.[7] It was accepted—and often expected—that aspiring artists would imitate the styles of established masters to acquire technique and internalize aesthetic principles, with the aim of surpassing them.[8] Artists and audiences alike understood who originated an individualized manner and who merely followed it.[9] Prestige attached not to replication, but to transformation: a signature-style reflecting a durable, personal link between an artist and a distinctive mode of expression forged over time, that could be publicly recognized as one’s own.[10]

---

[5] *See* Kadrey v. Meta Platforms, Inc., No. 23-cv-03417-VC, slip op. at 1–2 (N.D. Cal. June 25, 2025) (“Generative AI has the potential to flood the market with endless amounts of images, songs, articles, books, and more.”).

[6] Historically, visual artists invested often decades of their lives in training their eye-hand coordination, their micro-motoric skills and to develop their own vision on art. But Tolstoy held that this was all a waste of time. Lively children should not have to spend “years and hours learning nonsense and art and wasting their lives.” LEO TOLSTOY, WHAT IS ART? AND ESSAYS ON ART ch. XVII, (Aylmer Maude trans., Funk & Wagnals Co. 1904).

[7] *See A Brief Overview of the Dutch Art Market in the Seventeenth Century*, ESSENTIAL VERMEER, https://www.essentialvermeer.com/dutch-painters/dutch_art/ecnmcs_dtchart.html [https://perma.cc/T8JB-PSP3] (“Artists in the Netherlands primarily operated within a large, mostly free market, as they seldom received commissions from major patrons.”); *see also* HELLEKE VAN DEN BRABER, FROM MAKER TO PATRON (AND BACK) 11–12 (Bresser-Chapple trans., Utrecht University 2021), https://www.uu.nl/sites/default/files/2020-01-19_Oratie-Helleke-van-den-Braber-ENGELSTALIG.pdf [https://perma.cc/ELF9-M9QM] (“patronage relationships are characterized by a dynamic and risky exchange of value”).

---

[8] JAMES S. ACKERMAN, ORIGINS, IMITATION, CONVENTIONS: REPRESENTATION IN THE VISUAL ARTS 135 (MIT Press 2002), (“Imitation as the premoderns saw it operated forward; while the student was expected to copy one or more canonical masters of the past, the mature artist moved ahead from this experience into new and individualized expression.”).

[9] ANNA TUMMERS, THE EYE OF THE CONNOISSEUR: AUTHENTICATING PAINTINGS BY REMBRANDT AND HIS CONTEMPORARIES 59 (Amsterdam Univ. Press 2011) (citing Parisian writer and collector Roger de Piles, who wrote in his *Conversations sur la connaissance de la peinture* (1677) painters who “were unable to acquire a reputation of their own as they always worked for renowned masters,” implying that while these assistants could paint in a style very close to their master’s, they did not possess a “distinctive style of their own, for which they could take credit”); *id.* at 169 (Karel van Mander held that painters and art experts (*schilders en konstverstandigen*), the latter included the knowledgeable part of the public, were both “serious judges of style and authorship”); *see also* HELLEKE VAN DEN BRABER, *Patronage in the Arts: Theories and Contemporary Challenges*, *in* CULTURAL ECONOMICS & THE CREATIVE ECONOMY, CULTURAL FUNDING AND FINANCING 109, 116 (Carolina Dalla Chiesa & Anders Rykkja eds., Palgrave Macmillan 2026) [hereinafter *Patronage in the Arts*] (performing the alliance before an audience consolidates the relationship and signals both parties’ cultural capital; that audience, in turn, evaluates and legitimizes—or withdraws value from—the patronage exchange, the artist, and the work).

[10] *See* GIOVANNI PIETRO BELLORI, THE LIVES OF THE MODERN PAINTERS, SCULPTORS, AND ARCHITECTS 54–56 (Alice Sedgwick Wohl trans., Cambridge Univ. Press 2005) (distinguishing legitimate imitation (*imitatio*) oriented toward the Idea from servile copying of surface effects); Winckelmann argued that artists must internalize principles rather than replicate models. WINCKELMANN, *supra* note 2, at 21 (“If the artist builds upon this groundwork and allows the Greek rules of beauty to guide his hand and mind, he will be on the path which will lead him safely to the imitation of nature”); *id.* at 23 (Winckelmann quotes Michelangelo: ‘‘He who constantly follows others will never surpass them, and he who can create nothing of his own will make poor use of the skills of others.’”); *id.* (“The true taste he found in antiquity would have accompanied him constantly also in his contemplation of common nature, and all his observations of it would have become, through a sort of chemical transformation, his own essence and soul.”); *see also* RENÉ GIRARD, DECEIT,

That equilibrium no longer holds. No dexterous skill, prolonged apprenticeship, or reputational exposure is required. The output can be generated without end, effort, or permission.[11] Surrogate-style replaces rivalrous human emulation with unilateral extraction by systems that neither develop styles nor bear the social, temporal, or personal costs traditionally associated with authorship.[12]

Most pertinently, this Article focuses not only on AI outputs or training inputs, but on the act of training itself, and proposes an opt-in or statutory licensing model. The latter draws on established copyright mechanisms that replace individualized authorization with standardized statutory or collectively administered licensing arrangements. In the United States, 17 U.S.C. § 115 subjects the rights to make and distribute phonorecords of nondramatic musical works to compulsory licensing under specified conditions, including payment of statutory royalties.[13] Dutch copyright law provides a different model: certain reprographic

---

DESIRE, AND THE NOVEL 1–10 (Yvonne Freccero trans., Johns Hopkins Univ. Press 1965) (theorizing imitation as value-driven mimetic desire rather than formal resemblance); *see also* QUINTILIAN, INSTITUTO ORATORIA bk. X, ch. 2, at 76–77 (H.E. Butler trans., Loeb Classical Libr. 1921) (likening imitation to practical learning rather than mechanical repetition).

[11] *Kadrey*, slip op. at 1–2; *see also* Danny Friedmann, *Sweat and Subjectivity Copyright Impulses*, 36 FORDHAM INTELL. PROP. MEDIA & ENT. L.J. 170, 182–83 (2025) [hereinafter Friedmann, *Sweat and Subjectivity Copyright Impulses*] (“gAI-tools will become ever more powerful, democratizing effortless creativity for people without traditional creative skills, while the humans’ skills become less, and their input more passive.”).

[12] PIERRE BOURDIEU, THE RULES OF ART 82 (Susan Emanuel trans., Stanford Univ. Press 1995) (quoting Flaubert to illustrate the economic cost of disinterested art: “if the artist has no income, he must starve!”); *id.* at 65 (describing the poverty, misery, the “tragic humiliation of the poet” and the “exclusion and malediction” that often accompany the pursuit of autonomous art); *id.* at 28 (referring to an “elective renunciation,” where the writer sacrifices a temporal fortune for the sake of “spiritual riches”); *id.* at 85 (measuring the value of artistic production by the “cost in effort, in sacrifices of all kinds and, definitively, in time”).

[13] 17 U.S.C. §§ 115(a)(1)(A), (c)(1), (d)(1)(A). Section 115 expressly provides that the § 106(1) and (3) rights to make and distribute phonorecords of nondramatic musical works are subject to compulsory licensing and requires royalties for phonorecords made and distributed pursuant to the compulsory

copying is permitted without individualized authorization subject to payment of statutory remuneration, which is collected and distributed by the designated entity Stichting Reprorecht.[14] United Kingdom law illustrates yet another approach. The Copyright, Designs and Patents Act 1988 expressly recognizes copyright licensing schemes and licensing bodies and, in the educational context, permits limited copying and communication of extracts for non-commercial instruction subject to statutory conditions and the availability of licenses.[15] In practice, collective licenses administered by the Copyright Licensing Agency facilitate copying of protected content by businesses, public-sector organizations, and educational establishments.[16] Taken together, these regimes demonstrate several established mechanisms—compulsory licensing, remunerated statutory exceptions, and collective licensing—through which copyright law can reduce the transaction costs associated with obtaining permission from large numbers of rightsholders.[17] Following disclosure, signature-styles may be generated by AI

---

license. For digital music providers, § 115(d) additionally establishes a blanket compulsory license administered through the mechanical licensing collective.

[14] Auteurswet [Copyright Act] arts. 16h(1)–(2), 16l(1), (5) (Neth.) (providing that qualifying reprographic reproductions do not constitute infringement when the prescribed remuneration is paid and requiring that remuneration to be paid to a representative legal entity designated by the Minister, except where the user has agreed to pay the rightsholder directly); Decision of the Minister of Justice of 8 January 2003, No. 5202196/02/6, Netherlands Government Gazette (Stcrt.) 2003, No. 8, p. 11) (designating Stichting Reprorecht (Reprographic Reproduction Rights Foundation) as the entity responsible for collecting and distributing the remuneration provided for under Article 16h).

[15] Copyright, Designs and Patents Act 1988, c. 48, §§ 36(1)–(7), 116 (UK). Section 116 defines “licensing scheme” and “licensing body.” Section 36 permits educational establishments to copy and communicate limited extracts for non-commercial instructional purposes, subject to specified conditions, but provides that otherwise permitted acts are not permitted where licences authorizing those acts are available and the educational establishment knew or ought to have known of their availability.

[16] *Copyright Licensing Agency Licence*, GOV.UK https://www.gov.uk/find-licences/copyright-licensing-agency-licence [https://perma.cc/HNC6-6EWJ] (explaining that CLA licences are available where a business, public-sector organization, or educational establishment wishes to make copies of copyright-protected material and identifying photocopying, faxing, scanning, and emailing as forms of copying covered by the licensing context).

[17] BRENT A. LUTES ED., IDENTIFYING THE ECONOMIC IMPLICATIONS OF ARTIFICIAL INTELLIGENCE FOR COPYRIGHT POLICY: CONTEXT AND DIRECTION FOR ECONOMIC

systems if users pay compulsory royalties and ensure attribution. Such a regime balances the diffusion of stylistic innovation with fair remuneration and recognition for creators whose expressive identities are extracted, stabilized, and reproduced by generative technologies.

Grzegorz (Greg) Rutkowski, a Polish illustrator and concept artist, who contributed to “Dungeons & Dragons,” and “Magic: The Gathering,” trading cards and other games, has developed a signature-style of fantasy topics.[18] In 2022, the digital painter found that his name had been used as a prompt on Stable Diffusion over 93,000 times, 300,000 times since February 2023,[19] and 134,695 times on Midjourney in 2025, more than Rembrandt (128,143 times) or Caravaggio (38,994

---

RESEARCH 36–37, 49 (U.S. Copyright Office 2025) (explaining that individual licensing may entail transaction costs exceeding the value of individual works, that collective rights organizations can reduce transaction costs associated with large-scale licensing, and that collective intermediation reduces transaction costs by centralizing negotiations).

[18] Melissa Heikkilä, *This Artist Is Dominating AI-generated Art. And He’s Not Happy About It*, MIT TECH. REV. (Sept. 16, 2022), https://www.technologyreview.com/2022/09/16/1059598/this-artist-is-dominating-ai-generated-art-and-hes-not-happy-about-it/ [https://perma.cc/GE2P-3KMA].

[19] *Id.*; Martin Stew, *Artificial Intelligence: The Very Real Threat Posed to Artists by AI Technology*, ITVX (Feb. 27, 2023), https://www.itv.com/news/2023-02-27/artificial-intelligence-the-very-real-threat-posed-to-artists-by-ai-technology [https://perma.cc/7XBH-W98X] (“his name has been used 300,000 times as a prompt to make AI art – more than Picasso, Michelangelo, and Da Vinci combined”); Greg Rutkowski & Christopher Mims. *When AI Comes for Your Art*, WSJ PODCASTS (Mar. 7, 2023), https://www.wsj.com/podcasts/the-journal/when-ai-comes-for-your-art/6873601d-dc2f-496b-ac14-2c0829e7b068 [https://perma.cc/GB4A-5GAH] (Greg Rutkowski: “The last time I checked, my name has been used like 300,000 times.”).

times),[20] flooding search results with AI generated images falsely credited to him.[21] This adversely impacts Rutkowski’s opportunities to market and commercialize his work.[22]

A similar problem emerged in China. In 2023, Trik AI, the text-to-image generator of the social media site “Little Red Book” (*Xiaohongshu*), used the work of the artist “Snow Fish” as training data.[23] Snow Fish made a painting called “Kuafu,” about the eponymous Chinese myth from the book “Mountains and Seas.”[24] The generated surrogate-styles that mimic Snow Fish’s “Kuafu” led to a public outcry and artists were calling for a boycott of generative AI to generate their styles.[25]

---

[20] Richard Whiddington, *Here Are the Most Ripped-Off Artists on A.I. Platform Midjourney*, ARTNET (Oct. 28, 2025), https://news.artnet.com/art-world/midjourney-most-prompted-artists-2705404 [https://perma.cc/4ESD-ZUWV] (“For some, A.I. image generators pose an existential threat to the creative industries…, for others they’re an essential professional and personal tool.”); Emily Peng, *The Most-Used Prompts for AI Videos and Images*, KAPWING (Oct. 6, 2025), https://www.kapwing.com/blog/the-most-used-prompts-for-ai-videos-and-images/ [https://perma.cc/YYZ9-R5KH] (“The arguments around the right to invoke existing artists’ styles in image and video generation are complex, emotionally charged — and still unresolved.”).

[21] *See* Heikkilä, *supra* note 18.

[22] *See* Sarah Rose Sharp, *He’s Bigger Than Picasso on AI Platforms, and He Hates It*, HYPERALLERGIC (Oct. 5, 2022), https://hyperallergic.com/hes-bigger-than-picasso-on-ai-platforms-and-he-hates-it/ [https://perma.cc/WEU5-N9RK] (“Users of AI generators are producing images based on Rutkowski’s art, causing a signal-to-noise problem whereby artworks falsely credited to the artist are drowning out his actual work in Internet searches.”).

[23] Berry Wang & Jessie Yeung, *Chinese Artists Boycott Big Social Media Platform Over AI-Generated Images*, CNN BUS. (Sept. 28, 2023), https://edition.cnn.com/2023/09/28/tech/chinese-artists-boycott-ai-generator-intl-hnk [https://perma.cc/G7CM-8S75].

[24] *See* A CHINESE BESTIARY: STRANGE CREATURES FROM THE GUIDEWAYS THROUGH MOUNTAINS AND SEAS 178 (Richard E. Strassberg trans., Univ. of Cal. 2002) [hereinafter A CHINESE BESTIARY] (“Kuafu” is a myth about chasing the sun and running to where it set, drinking the Yellow River, Wei River and Grand Lake, and still dying of thirst. The myth is indeed about hubris, endurance and tragic aspiration.).

[25] *See* Wang & Yeung, *supra* note 23.

By early 2025, a phenomenon widely described as “Ghiblification” began to shape visual culture.[26] Social media was deluged with AI generated “Ghibli” images, mimicking the Japanese Studio Ghibli’s iconic animation style.[27] According to co-founder Miyazaki Hayao it was done so convincingly that he strongly condemned the trend,[28] revealing an existential anxiety among artists provoked by generative AI.[29]

---

[26] *See* Erik Hoel, *Studio Ghibli Style and the Draining of Meaning*, GOETHE INST. (June 2025), https://www.goethe.de/prj/zei/en/art/26731148.html [https://perma.cc/MAE2-GAUS] [hereinafter Hoel, *Studio Ghibli Style*] (“[t]he internet’s Ghiblification was not an accident. Changing a photo into an anime style was specifically featured in OpenAI’s original announcement.”).

[27] Edward Lee reported that the CEO of OpenAI, Sam Altman, of all people, Ghibli-fied his profile picture on X, and had regularly posted ChatGPT-created Ghibli style images on his X feed. Lee’s had two hypotheses for this conduct: “[A]ltman is gaslighting us with the controversy over [C]hat[GPT]’s ability to produce studio [G]hibli-style images.” Lee noted that if the controversy was for PR, then it worked out well for OpenAI: “Altman said they got 1 million new users in 1 hour!” Lee’s second theory was that OpenAI had struck a secret licensing deal with Studio Ghibli. Edward Lee, *Is Sam Altman Gaslighting Us with Studio-Ghibli Styled Images for PR or Has He Struck a Licensing Deal with the Studio?,* CHAT GPT IS EATING THE WORLD (Apr. 1, 2025), https://chatgptiseatingtheworld.com/2025/04/01/is-sam-altman-gaslighting-us-with-studio-ghibli-styled-images-for-pr-or-has-he-struck-a-licensing-deal-with-the-studio/ [https://perma.cc/RH3S-BGFS] [hereinafter *Is Sam Altman Gaslighting Us*]. Even though Lee posted on April 1st, this Author does not think the professor meant it as a prank.

---

[28] *See* Esha Kher, *Studio Ghibli-Style AI Images and the Legal Questions They Raise*, WASH. J.L. TECH. & ARTS (Apr. 17, 2025), https://wjlta.com/2025/04/17/studio-ghibli-style-ai-images-and-the-legal-questions-they-raise/ [https://perma.cc/E5KT-W8V8] (recounting that critics see AI generated Ghibli-style images as hollow imitations of Hayao Miyazaki’s distinct style – a style Miyazaki himself called “an insult to life itself” when produced by AI. It explains that U.S. law does not protect artistic style per se, only the original works of authorship, but notes that what people refer to as “style” can include recognizable, discrete elements of a work. Thus, if AI outputs include specific expressive elements unique to Studio Ghibli’s films, there could still be an infringement argument); *see also CODA Issues Written Request to OpenAI Regarding Sora 2*, CODA (Oct. 28, 2025), https://coda-cj.jp/en/news/817/ [https://perma.cc/Z5QF-ARCV] (CODA (Content Overseas Distribution Association), a Japanese trade organization of content providers, including Studio Ghibli, has sent a letter to OpenAI to stop training its AI-models on their copyrighted content); *see also* Amanda Silberling, *Studio Ghibli and Other Japanese Publishers Want OpenAI to Stop Training on Their Work*, TECHCRUNCH (Nov. 3, 2025), https://techcrunch.com/2025/11/03/studio-ghibli-and-other-japanese-publishers-want-openai-to-stop-training-on-their-work/ [https://perma.cc/E3FC-SZ64] (“OpenAI’s approach to working with copyrighted content is to ask forgiveness, not permission, which has made it all too easy for users to generate photos and videos of copyrighted characters and deceased celebrities”); Maxwell Zeff, *OpenAI’s Viral Studio Ghibli Moment Highlights AI Copyright Concerns*, TECHCRUNCH (Mar. 26, 2025), https://techcrunch.com/2025/03/26/openais-viral-studio-ghibli-moment-highlights-ai-copyright-concerns/ [https://perma.cc/TR9D-FAYK] (“In a statement to TechCrunch, an OpenAI spokesperson says that while ChatGPT refuses to replicate ‘the style of individual living artists,’ OpenAI does permit it to replicate ‘broader studio styles.’”).

[29] Research has shown that Mr. Miyazaki’s sentiment is broadly felt by artists. For example, in this survey of 22 digital artists, many artists perceive AI generation of their styles as unethical, since the AI-models were trained with their works without authorization. Moreover, they often think that AI systems lack agency since they have no intention or knowledge, that no human expression is possible, that the generation process is deficient because there is no control, no incremental change, and no experimentation. Many have described the AI-generated images as soulless and unoriginal. Lixuan Zhang et al., *The Rise of AI Art: A Look Through Digital Artists’ Eyes*, FIRST MONDAY (Apr. 7, 2025), https://firstmonday.org/ojs/index.php/fm/article/download/13809/12001?inline=1&p4 [https://perma.cc/CX5W-XJHU].

Absent legal intervention, artists may rationally decline to invest time and efforts in developing distinctive practices, depriving human culture of signature-styles and undermining the conditions for creative flourishing.

This concern is compounded by the foundational conditions of AI development: insofar as generative models have been trained on copyrighted works without prior authorization,[30] the resulting surrogate styles may be understood as unoriginal twice over—both in their production and in their imitation of artists’ distinctive practices.

By contrast, no such developmental or personal connection exists between an AI-system and the styles it produces. Although individual models may exhibit a limited aesthetic bandwidth, generative AI systems remain confined to producing surrogate-styles rather than genuinely new signature-styles.[31] Surrogate-style thus exemplifies a wider pattern of surrogate extraction, in which law confronts systems that simulate the outputs of human agency while hollowing out its social foundations.

This Article proceeds as follows. Part II distinguishes style from signature-style and surrogate-style, situating these concepts in art history, aesthetics, and copyright doctrine. Part III argues that an artist’s signature-style may qualify as copyrightable original expression when recurring, author-specific expressive choices cohere into a recognizable pattern across a defined body of work, and that generative AI’s extraction and reproduction of such patterns challenges conventional limits on protection rooted in merger, scènes à faire, and fair use. Part IV evaluates competing doctrinal pathways for addressing surrogate-style. This includes analysis of a flipped merger doctrine; moral rights; “look and feel”; trademark law; unfair-competition principles; extensions of plagiarism doctrine; and self-regulation by the AI service providers and technological self-defense by the artists. Part V advances a normative framework centered on opt-in or statutory licensing mechanisms that preserve doctrinal coherence while enabling lawful, scalable markets for AI training and use. The Article concludes by arguing that, absent such intervention, the legal system risks normalizing a regime of expression without authorship effectively eroding not only artists’ livelihoods but the conditions for creative flourishing itself.

---

[30] Some have called this practice “AI’s ‘original sin.’” Edward Lee, *Fair Use and the Origin of AI Training*, 63 HOUS. L. REV. 104, 114 (2025) [hereinafter *Fair Use and the Origin of AI Training*].

[31] *See* Kyle Chayka, *A.I. Is Homogenizing Our Thoughts*, THE NEW YORKER (June 25, 2025), https://www.newyorker.com/culture/infinite-scroll/ai-is-homogenizing-our-thoughts [https://perma.cc/WPJ3-L86Y] (“A.I. is a technology of averages: large language models are trained to spot patterns across vast tracts of data; the answers they produce tend toward consensus, both in the quality of the writing, which is often riddled with clichés and banalities, and in the calibre of the ideas.”).

## II. STYLE, SIGNATURE-STYLE, AND SURROGATE-STYLE

The legal difficulty identified in the Introduction—how to address expressive substitution without collapsing copyright’s foundational limits—turns on a persistent conceptual confusion about style. Courts, commentators, and regulators frequently invoke style as something intuitively recognizable yet doctrinally elusive.[32] This Part distinguishes three concepts that doctrine routinely conflates: style, signature-style, and surrogate-style. The distinction is not merely aesthetic but also is legally dispositive.

---

[32] *See, e.g.,* Bleistein v. Donaldson Lithographing Co., 188 U.S. 239, 250–51 (1903) (framing style as perceptible but unsuitable for doctrinal use as determinative legal test: “Personality always contains something unique. It expresses its singularity even in handwriting, and a very modest grade of art has in it something irreducible, which is one man's alone.” Justice Holmes characterizes the attempt by "persons trained only to the law" to act as "final judges of the worth of pictorial illustrations" as a "dangerous undertaking"); Justin Hughes, *The Philosophy of Intellectual Property*, 77 GEO. L.J. 287, 339 (1988) [hereinafter Hughes, *The Philosophy of Intellectual Property*] (noting that a property system based on the personality justification will face “difficulty finding reliable indicia” to determine when an individual has a “personality stake” in an object); Michelle Brownlee, *Safeguarding Style: What Protection Is Afforded to Visual Artists by the Copyright and Trademark Laws*, 93 COLUM. L. REV. 1157, 1159 (1993) (“Although this definition may not completely elucidate the concept of ‘style,’ it is precisely the elusiveness of this definition that is at the heart of the difficulty in applying copyright law to the appropriation of the ‘style’ of visual art works.”); Jane C. Ginsburg, *The Concept of Authorship in Comparative Copyright Law*, 52 DEPAUL L. REV. 1063, 1080–81 (2003) (reasoned that the “imprint of its author’s personality” makes sense “in the context of literary and artistic works that reflect their creators' individual, style, but it becomes considerably more elusive the more informational or functional the work becomes”); Mannion v. Coors Brewing Co., 377 F. Supp. 2d 444, 456–57 (S.D.N.Y. 2005) (Judge Kaplan explaining that in visual works the distinction between idea and expression can become difficult to apply and discussing photographic choices (pose, lighting, mood, composition) that often function like style markers, but translate them into more conventional doctrinal language); U.S. COPYRIGHT OFF., COPYRIGHT AND ARTIFICIAL INTELLIGENCE, PART 3: GENERATIVE AI TRAINING 66 (May 2025) [hereinafter GENERATIVE AI TRAINING] (exploring how generative AI can produce works that are so similar in style “that the average person cannot discern a difference in the marketplace,” potentially creating direct competition for the original creators).

Style, properly understood, is diffuse and circulatory. Signature-style is individualized and publicly legible. Surrogate-style, by contrast, is extractive: it simulates the expressive identity of a human author while bypassing the social, temporal, and normative processes through which such identity is formed. Only by separating these categories can law address the challenges posed by generative AI without undermining the idea-expression dichotomy or overextending copyright protection.

## A. STYLE

Some style-icons invite people to mimic certain styles.[33] If these styles can be characterized as predominantly idea-based, then progress is promoted by the diffusion of these styles.[34] Courts and commentators frequently invoke “style” without specifying which features of style law must leave unprotected.[35] Art history’s long-standing classificatory practices help clarify this point. Works are routinely grouped by period,[36] movement, school, and technique.[37] Periods designate historical eras; movements refer to articulated intellectual or normative programs;[38] schools describe geographically or pedagogically linked groups;[39] and techniques denote repeatable formal methods.[40] None of these categories, standing alone, corresponds to what copyright law protects.[41]

---

[33] A style icon or a creator who serves as a symbolic point of reference, is one who constructs a recognizable position that others can align with. *See* BORDIEU, *supra* note 12, at xix (arguing that scientific analysis of the social conditions of a work’s production allows a reader to rediscover the singularity of the creator by reconstructing the “space in which the author finds himself encompassed”).

[34] *See* IGOR STRAVINSKY, POETICS OF MUSIC: IN THE FORM OF SIX LESSONS 56 (Arthur Knodel & Ingolf Dahl trans., 1947). (“The artist imposes a culture upon himself and ends by imposing it upon others. That is how tradition becomes established.”).

[35] *See, e.g.*, *Bleistein*, 188 U.S. at 251; Hughes, *The Philosophy of Intellectual Property*, *supra* note 32, at 339; Brownlee, *supra* note 32, at 1159; Ginsburg, *supra* note 32, at 1080–81; *Mannion*, 377 F. Supp. 2d at 456–57; GENERATIVE AI TRAINING, *supra* note 32, at 66.

[36] *See* FRED S. KLEINER, GARDNER’S ART THROUGH THE AGES: A CONCISE GLOBAL HISTORY 5 (2nd ed. 2009) (“Period style refers to the characteristic artistic manner of a specific time, usually within a distinct culture.”).

[37] *See id.* at 8 (“The processes artists employ, such as applying paint to canvas with a brush, and the distinctive, personal ways they handle materials constitute their *technique.*”).

Thus, the Renaissance (c. 1400–1600) qualifies as a movement because of its explicit humanist agenda and theorized revival of antiquity.[42] The Baroque (c. 1600–1750),[43] characterized by dramatic motion, emotional intensity, and heightened realism, is more often treated as a style-dominant formation whose coherence was recognized retrospectively rather than programmatically.[44]

---

[38] *See id.* at 364 (citing Baudelaire’s definition of modernity as “the transitory, the fugitive, the contingent,” which serves as a foundational concept for the Impressionist movement).

[39] *See id.* at 7 (“Sometimes a group of artists works in the same style at the same time and place. Art historians designate such a group as a *school*.”); *see also* Danny Friedmann, *Creation and Generation Copyright Standards*, 14 N.Y.U. J. INTELL. PROP. & ENT. L. 51, 112 (2024) [hereinafter Friedmann, *Creation and Generation*].

[40] *See* KLEINER, *supra* note 36, at 8.

[41] Friedmann, *Sweat and Subjectivity Copyright Impulses*, *supra* note 11, at 179 (stating that copyright’s function is “to incentivize and preserve human original expression”).

[42] *Florence and Central Italy, 1400–1600 A.D.*, METRO. MUSEUM OF ART: HEILBRUNN TIMELINE OF ART HISTORY, https://www.metmuseum.org/toah/ht/08/eustc.html [https://perma.cc/C469-AGCX] (“Founded primarily on the rediscovery of classical texts and artifacts, Renaissance culture looks to heroic ideals from antiquity and promotes the study of the liberal arts, centering largely upon the individual’s intellectual potential.”).

[43] *Baroque Art and Architecture*, THE ART STORY, https://www.theartstory.org/movement/baroque-art-and-architecture/ [https://perma.cc/H3JA-RBNT] (“Artists followed suit by reviving Renaissance ideals of beauty, infusing into the era's artwork, music, and architecture a revived nod to classicism further enhanced by a new exuberant extravagance and penchant for the ornate.”).

[44] HEINRICH WÖLFFLIN, PRINCIPLES OF ART HISTORY 96 (Jonathan Blower trans., Getty Rsch. Inst. 2015) (1915) (asserting that defining the differences that lead from one style to another (such as the Baroque) is a task for ex post “detailed historical accounts” that must employ “essential concepts” to create a coherent picture of the period).

Neoclassicism (c. 1750–1850),[45] by contrast, again reflects a strongly articulated movement, normatively theorized and pedagogically enforced, albeit reframing classical ideals through Enlightenment rationalism.[46]

Techniques illustrate the point most clearly. *Chiaroscuro*—the modeling of form through light and shadow—is not a style but a method.[47] While refined by Caravaggio into dramatic *tenebrism*, it was also employed earlier by Leonardo da Vinci and later transformed across schools and centuries.[48] Techniques and general stylistic vocabularies have always circulated freely. Their diffusion is not parasitic but constitutive of artistic development.

Historically, style was relentlessly mimicked in workshops. Particularly among the Dutch masters of the seventeenth century, apprenticeships and artistic pilgrimages[49] depended, at least initially, on absorption and imitation.[50] Copying functioned as essential transmission, not as a claim of authorship.

---

[45] *Neoclassicism*, THE ART STORY, https://www.theartstory.org/movement/neoclassicism/ [https://perma.cc/QG8U-K7ES] (“The primary Neoclassicist belief was that art should express the ideal virtues in life and could improve the viewer by imparting a moralizing message.”).

[46] *See* HUGH HONOUR, NEOCLASSICISM 13–15 (Penguin Books, 1968) (defining Neoclassicism as the style of the Enlightenment, seeking a world governed by “immutable laws of reason and equity” and a “rational humanitarianism,” noting that eighteenth-century critics and theorists described it as the “true style” and a “reassertion of timeless truths” rather than just a fashion, and characterizes Neoclassicism as an “eminently teachable” style that became the “stock in trade of l’art officiel”).

[47] *Chiaroscuro, Tenebrism, and Sfumato*, THE ART STORY, https://www.theartstory.org/definition/chiaroscuro-tenebrism-sfumato/ [https://perma.cc/9YG6-HSB7] (“The era's artists accomplished this through new techniques centered upon the manipulation of light and dark, the father of which was chiaroscuro. Combining two Italian words - chiaro, 'light' or 'clear,' and scuro, 'dark' or 'obscure,' it became an artistic method using gradations of light and shadow to create convincing three-dimensional scenes where figures and objects appeared as solid forms.”).

[48] *Id.*

---

[49] For every serious Western painter in the Renaissance, Baroque and Neoclassicism, staying a period of time in Italy, especially Florence, Rome and Venice, was a formative pilgrimage. There was a French Academy in Rome, founded in 1666, which demonstrates that a stay in Italy was institutionalized as a compulsory training ground for French painters. It was abolished in 1793. *See* Kathryn Calley Galitz, *The French Academy in Rome*, THE MET (Oct. 1, 2003), https://www.metmuseum.org/essays/the-french-academy-in-rome [https://perma.cc/E85W-AALZ].

[50] Anastasia Dittmann, *“Imitation Is the Means, Not the End, of Art” – Peter Paul Rubens und Sir Joshua Reynolds über die Grammatik Antiker Skulptur*, KUNSTGESCHICHTE: OPEN PEER REVIEWED JOURNAL (2010), https://www.kunstgeschichte-ejournal.net/archiv/2010/dittmann/ [https://perma.cc/39UV-8UT5] (the Flemish (Southern Netherlands) painter Rubens wrote in his De imitation statuarum (1610) that “imitation is the means, not the end, of art”); Angela Ho, *Confronting the Golden Age: Imitation and Innovation in Dutch Genre Painting, 1680-1750 by Junko Aono*, HISTORIANS OF NETHERLANDISH ART REVS. (Apr. 2016) (book review), https://hnanews.org/hnar/reviews/confronting-golden-age-imitation-innovation-dutch-genre-painting-1680-1750/ [https://perma.cc/5KKZ-4CBK] (“Aono seeks to demonstrate that the artists’ turn to artistic precedents was not the sign of diminished skill or creativity, but instead a sophisticated strategy in a particular set of socio-economic circumstances.”). (“What fame Athens formerly had as the school of learning; how in later times Rome was considered the breeding school of painting; and how it knew to attract its pupils from all regions by its fine examples; indeed how many, with great zeal, bade their fatherland farewell and turned themselves thither to satisfy their desire and inclination—we have more than once previously indicated, and it stands to be further confirmed by the example of the eminent painter . . .,” original in Dutch: “*Wat roem oudtyts Athene de School der Geleertheid gehad heeft : hoe in later tyd Rome, de Kweekschool der Schilderkonst geacht wiert te wezen : als ook hoe zy hare Leerlingen uit alle oorden, om hare schoone voorwerpen, heeft weten uit te lokken; ja hoe met groote drift velen hun Vaderlant vaarwel zeiden, derwaarts zig wendende, om hunne zucht, en neiginge te voldoen, hebben wy meer als eens voorheen aangewezen, en staat nader bekragtigt te worden, door het voorbeeld van den voornamen Konstschilder . . .* ”); II DE GROOTE SCHOUBURGH, ARNOLD HOUBRAKEN 21 (1718–21) (Houbraken claims that during a certain period, Rembrandt's style was so universally praised that "everything had to be shaped on that last" (“alles op die leest moest geschoeit wezen”) to please the world); In 1621, the Flemish painter Anthony van Dyck made a trip to Italy, including Venice, Rome, Florence, Bologna and Genoa, remaining there until 1627 when he returned to Antwerp. “[H]is impressions and observations are

Art theory consistently condemned *imitatio servilis*—the mechanical reproduction of surface effects[51]—while endorsing imitation aimed at internalizing principles. From Bellori[52] to Winckelmann,[53] legitimate imitation required transformation rather than replication. Imitation was selective and

---

recorded in his Italian Sketchbook now in the Devonshire Collection at Chatsworth House (UK).” *Anthony van Dyck*, THYSSEN-BORNEMISZA MUSEO NACIONAL, https://www.museothyssen.org/en/collection/artists/dyck-anthony-van [https://perma.cc/GW3N-YJP9]; “Van Dyck used his Italian sketchbook, not only as a copy book and a source of motifs for paintings, but as a visual diary incorporating his critiques of works by Italian artists; to point out how Van Dyck's Italian works reflect contemporary ideas such as decorum as well as the theory and practice of artistic imitation; and to consider how Van Dyck's Italian portraits might indicate some of the customs and cultural values of the Genoese patriciate for whom most of the paintings were produced.” I-II SUSAN J. BARNES, VAN DYCK IN ITALY: 1621–1628 (1986) (Ph.D. dissertation, New York University); *Renaissance Through Contemporary Art History, Caravaggio and Caravaggisti in 17th-Century Italy,* UEN, https://uen.pressbooks.pub/arth2720/chapter/caravaggio-and-caravaggisti-in-17th-century-europe/ [https://perma.cc/XM3T-MDL3] (pointing to Dutch, Spanish and French painters, called “Caravaggisti,” who went to Italy to study and imitate Caravaggio).

[51] MARCUS TULLIUS CICERO, DE ORATORE BK. II, § 244, at 379 (E.W. Sutton trans., H. Rackham completion & intro., Harvard Univ. Press 1967) (55 B.C.E.). (“As regards words, however, the laughter is awakened by something pointed in a phrase or reflection. But just as, with the former kind, both in narrative and in mimicry, all likeness to buffoons in pantomime is to be avoided, so in this latter case the orator must scrupulously shun all buffoonish raillery.”) ; Bellori condemns painters who imitate nature mechanically without intellectual selection, arguing that Caravaggio’s followers reduced painting to surface effects and convenience, abandoning invention, *disegno* (design and drawing), and *istoria* (a narrative illusion of reality to move the viewer) in favor of easy, effect-driven imitation. BELLORI, *supra* note 10 at 57–62, 179–86.

[52] By “wise imitation” (*imitatio sapiens*), Bellori meant an intellectually governed imitation that selects and perfects nature according to an ideal form, in contrast to the slavish copying of appearances—symbolized by the ape—which merely reproduces nature’s accidents without judgment. BELLORI, *supra* note 10, at 41.

[53] WINCKELMANN, *supra* note 2, at 25 (argued for the supremacy of Greek art, as embodying “ideal beauties” superior to nature itself, marked by a Platonic pursuit of perfected form); *id.* at 33 (characterized by the Greek ideal of “noble simplicity and quiet grandeur”).

eclectic: artists were encouraged to imitate the best parts of many, not the totality of one.[54] Painters internalized style, not by copying one work, but by absorbing composition, color, harmony, treatment of anatomy, handling of light, the level of emotional restraint or intensity.[55]

Copyright doctrine mirrors this structure. The idea-expression dichotomy presupposes that general styles, techniques, and conventions must remain free if creative progress is to occur.[56] Protecting style *simpliciter* would freeze artistic vocabularies and undermine competition, and that premise is not challenged.

## B. SIGNATURE-STYLE

In a previous article,[57] and an encyclopedia entry,[58] this Author used the term signature-style to describe styles idiosyncratically[59] connected to a particular artist.[60] This Article emphasizes that a signature-style is also diachronically developed, and that the individualized connection between artist and style as such is recognized by the public.

---

[54] BELLORI, *supra* note 10, at 58 (“Now Zeuxis, who chose from five virgins to fashion the famous image of Helen that Cicero held up as an example to the orator, teaches both the painter and the sculptor to contemplate the Idea of the best natural forms by choosing them from various bodies, selecting the most elegant. For he did not believe that he would be able to find in a single body all those perfections that he sought for the beauty of Helen, since nature does not make any particular thing perfect in all its parts.”).

[55] WINCKELMANN, *supra* note 2, at 25; BELLORI, *supra* note 10, at 58; *see generally*, ARTHUR WESLEY DOW, COMPOSITION: A SERIES OF EXERCISES IN ART STRUCTURE FOR THE USE OF STUDENTS AND TEACHERS (Doubleday, Page & Co. 1913); *see also Elements of Art*, Ms. S. Trujillo, https://www.strujillo.ca/elements-of-art.html [https://perma.cc/8P2G-523H].

[56] *See* Jane C. Ginsburg, *Creation and Commercial Value: Copyright Protection of Works of Information*, 90 COLUM. L. REV. 1865, 1868 (1990) (“[N]o matter how much original authorship the work displays, the facts and ideas it exposes are free for the taking . . . .”).

[57] *See* Danny Friedmann, *Copyright as Affirmative Action for Human Authors Until the Singularity*, 73 GRUR INT’L 1, 1–2 (2024) [hereinafter Friedmann, *Copyright as Affirmative Action*].

[58] *See* Danny Friedmann, *Copyright Infringement of AI-Generated Output*, *in* ELGAR CONCISE ENCYCLOPEDIA OF AI AND THE LAW 124, 126 (Ryan Abbott & Elizabeth Rothman eds., 2025) [hereinafter Friedmann, *Copyright Infringement of AI-Generated Output*].

[59] Edward Lee pointed out that case law, including *Dr. Seuss Enters., L.P. v. Penguin Books USA, Inc.,* 109 F.3d 1394 (9th Cir. 1997) and Steinberg v. Columbia Pictures Indus., Inc., 663 F. Supp. 706 (S.D.N.Y. 1987) “already recognize that an artist’s distinctive style is a part of expression and may fall within copyright protection.” *Studio Ghibli v. OpenAI: Is This the Next U.S.*

This Article normatively argues for the protection of signature-style, based on a Girardian theory on mimicry,[61] which makes clear that when generative AI mimics a style it is not rivalrous-imitation between humans, but value extraction.[62] This can erode incentives to develop genuinely innovative modes of expression. On the one hand LLMs, text-to-image models, and diffusion models can statistically reproduce stylistic patterns.[63] Conversely, the world-model

---

*Copyright Lawsuit to Drop?*, CHAT GPT IS EATING THE WORLD (Mar. 28, 2025), https://chatgptiseatingtheworld.com/2025/03/28/ghibli-studios-v-openai-is-this-next-u-s-copyright-lawsuit-to-drop/ [https://perma.cc/RX8C-9QWZ].

[60] *See* Justin Hughes, *The Personality Interest of Artists and Inventors in Intellectual Property*, 16 CARDOZO ARTS & ENT. L.J. 81, 88 (1998) [hereinafter Hughes, *The Personality Interest of Artists and Inventors*] (“In some situations, a work’s origin may cry out to the whole world. It does not take much familiarity with modern painting to recognize most of Picasso’s work as Picasso or most of Miro’s work as Miro.”).

[61] *See* DECEIT, DESIRE, AND THE NOVEL, *supra* note 10, at 7 ("A *vaniteux* will desire any object so long as he is convinced that it is already desired by another person whom he admires. The mediator here is a *rival*, brought into existence as a rival by vanity, and that same vanity demands his defeat.”); RENÉ GIRARD, MIMESIS AND THEORY: ESSAYS ON LITERATURE AND CRITICISM, 1953–2005, 242 (Robert Doran ed., Standford Univ. Press 2008) [hereinafter GIRARD, MIMESIS] (“Economic life is an example of an internal mediation that produces an enormous, even a frightening amount of innovation, since it ritualizes and institutionalizes mimetic rivalry, the rules of which are willingly obeyed.”).

[62] *See* DECEIT, DESIRE, AND THE NOVEL, *supra* note 10, at 7 (Girard describes the origin of mimetic rivaly among humans: “A vaniteux will desire any object so long as he is convinced that it is already desired by another person whom he admires.”); *id.* at 85 (“As the role of the metaphysical grows greater in desire, that of the physical diminishes in importance. As the mediator draws nearer, passion becomes more intense and the object is emptied of its concrete value.”).

[63] *See* Kai Riemer & Sandra Peter, *Conceptualizing Generative AI As Style Engines: Application Archetypes and Implications*, 79 INT’L J. INFO. MGMT. 1, 2–3 (2024) (proposing an alternative account of gAI as a style engine: a system that translates all features of the world into manipulable patterns, thereby collapsing the distinction between objects and their appearances).

approaches can account for their internal coherence.[64] However, neither system can generate the expressive dimension of style grounded in lived experience, emotion, and value.

During the long periods of time when a painter was imitating and emulating a style, the beginning of their own style germinated. By observing other painters’ styles a painter would catch the light, and via her own personality, lived experiences and aesthetic preferences, her artistic soul, in a sense, refractures that light into something new:[65] a signature-style.

Rembrandt’s artistic journey is an example. Through prolonged imitation, emulation, and transformation,[66] Rembrandt developed a style inseparable from his personality.[67] While Rembrandt probably never saw a Caravaggio painting firsthand,[68] he encountered Caravaggesque works through the Utrecht *Caravaggisti*

---

[64] *See* Yann LeCun, *A Path Towards Autonomous Machine Intelligence Version 0.9.2*, OPENREVIEW 2 (June 27, 2022), https://openreview.net/pdf?id=BZ5a1r-kVsf [https://perma.cc/2L4W-UE74] (A world model is defined broadly as an internal model of how the world works).

[65] HERBERT SPENCER, FIRST PRINCIPLES, pt. II, chs. XVII–XVIII, § 145, at 225 (2d ed. 1867) (Style that splits into other styles can be thought of as Spencer’s “progressive differentiation.” “Evolution is an integration of matter and concomitant dissipation of motion; during which the matter passes from an indefinite, incoherent homogeneity to a definite, coherent heterogeneity; and during which the retained motion undergoes a parallel transformation.”).

[66] Compare this with “*translatio*,” “*imitation*” and “*aemulatio*,” as Erasmus advised. In “The Copia,” the Dutch humanist Erasmus advises authors to follow the path of *translatio*, *imitatio* and *aemulatio*. DESIDERIUS ERASMUS, ON COPIA OF WORDS AND IDEAS (*DE UTRAQUE VERBORIUM AC RERUM COPIA*) bk I, ch. IX (Donald B. King & H. David Rix trans., Marquette Univ. Press 2012) (Erasmus advises authors to translate from Greek to Latin); throughout bk. 1 (students should read classic authors and commit their figures and turns of phrase to memory); bk. I, ch. IX (students should not only imitate rich passages in classical authors, but should attempt to equal or even improve upon them).

[67] Rembrandt Harmenszoon van Rijn’s signature-style became so famous that he is known by his first name the world over, just like Michelangelo (di Lodovico Buonarroti Simoni).

[68] *Rembrandt and Caravaggio*, KUNSTGESCHIEDENIS KLU, https://www.klu.nl/en/rembrandt-and-caravaggio/ [https://perma.cc/8HF8-JEZS] (“It is important to note that Rembrandt and Caravaggio never met. Also, Rembrandt never travelled to Italy where he could have possibly seen works by Caravaggio with his own eyes.”); Waldemar Januszczak, *Caravaggio and Rembrandt*, WALDEMAR.TV (Mar. 12, 2006),

and Rembrandt’s teacher Pieter Lastman was in Rome when Caravaggio was there too.[69] His early use of *chiaroscuro* reflects this influence, yet he rapidly starts to show radical *chiaroscuro*, to decorate faces as sites of interiority, not idealization, compression of narrative into a single moral or psychological moment.[70]

In the span of about eight years, Rembrandt advanced from pupil to master, with a fully recognizable signature-style emerging in the process.[71] Figures

---

https://waldemar.tv/2006/03/caravaggio-and-rembrandt/ [https://perma.cc/EWK3-VPVR] (“Rembrandt not only never met Caravaggio, but, amazingly, never saw a Caravaggio painting.”).

[69] *See Rembrandt and Caravaggio, supra* note 68 (“[T]he Utrecht Caravaggists may have had a role to play.” and “Pieter Lastman (1583-1633). This teacher of Rembrandt is said to have ensured that the Dutch painter was aware of Caravaggio's style. Lastman was in Rome between 1600 and 1606 at a time when Caravaggio was also there.”).

[70] GEORG SIMMEL, REMBRANDT: AN ESSAY IN THE PHILOSOPHY OF ART 8, 10 (transl. and ed. Alan Scott & Helmut Staubmann 2005) (writing that Rembrandt rapidly shifted toward a style where movement is “animated from within itself,” appearing as something “prepared in the deepest psychic stratum” and about how Rembrandt captures the “totality of life” in a single moment).

[71] Piet Bakker, *Rembrandt van Rijn, in* THE LEIDEN COLLECTION CATALOGUE (Arthur K. Wheelock Jr. & Elizabeth Nogrady eds., 4th ed. 2023), https://www.theleidencollection.com/artists/rembrandt-van-rijn/ [https://perma.cc/2VNV-59HA] (Rembrandt moved to Amsterdam in 1625 to complete his training with the leading painter of his day, Pieter Lastman (1583–1633), with whom, according to Arnold Houbraken, he stayed for six months.”); *see also Rembrandt*, THE BRITISH MUSEUM, https://www.britishmuseum.org/collection/term/BIOG43386 [https://perma.cc/6VCJ-Y5WR] (noting that Rembrandt was a pupil of Pieter Lastman from 1624–25 “for about six months”); H. Perry Chapman, *Rembrandt and The Leiden Collection, in* THE LEIDEN COLLECTION CATALOGUE (Arthur K. Wheelock Jr. & Elizabeth Nogrady eds., 4th ed. 2023), https://www.theleidencollection.com/essays/rembrandt-and-the-leiden-collection/ [https://perma.cc/UDZ2-GCJT] (explaining that Rembrandt returned to Leiden in 1625 and set up as an independent master, and that his early works transformed Lastman’s themes and compositions through emulation while developing an increasingly distinctive style, turning Rembrandt in the early 1630s into “the most famous and innovative, most in-demand painter” in Amsterdam); *see also* Arthur K. Wheelock Jr., *Rembrandt as Universal Artist, in* THE LEIDEN COLLECTION CATALOGUE (Arthur K. Wheelock Jr. & Elizabeth Nogrady eds., 4th ed. 2023), https://www.theleidencollection.com/essays/rembrandt-as-universal-artist/ [https://perma.cc/52W2-H8F6] (noting that after returning to Leiden in 1626,

became psychologically inward, light selective and sculptural, not illustrative brushwork loosened, surfaces became tactile.[72] By 1629, the Dutch poet and diplomat Constantijn Huygens already recognized Rembrandt as exceptional,[73]—not as a Lastman imitator, but as something original.[74] In 1632 Rembrandt sealed his mastership with the painting, in his signature-style, “The Anatomy Lesson of Dr. Nicolaes Tulp.”[75]

A signature-style is recognizable to audiences, markets, and institutions. That recognition confers economic and reputational value and enables the style to function as a proxy for the author’s creative presence. Signature-style reflects not

---

Rembrandt “matured quickly as an artist” and produced history paintings that emulated and competed with Lastman’s by treating the same subjects in more dynamic ways); GARY SCHWARTZ, REMBRANDT: HIS LIFE, HIS PAINTINGS 20–21, 33, 40, 42, 44–49 (Guild Publishing London, 1985) (explaining that, after approximately six months with Lastman, Rembrandt returned to Leiden and began working independently; his earliest history paintings remained heavily dependent on Lastman’s motifs and compositions, but by 1626 his art had begun to take a subtler, increasingly individual direction, followed in 1627 by an abrupt turn toward Utrecht-inspired chiaroscuro).

[72] SIMMEL, *supra* note 70, at 14–15 (Rembrandt’s figures are “shaken out of the depths of life” and “illuminated to [their] depths,” making the “fates of the inner life” emotionally accessible, describing this as a shift toward the “highest degree of tenderness, restraint and modesty” of the soul, contrasting the rationalistic clarity of the Renaissance); *id.* at 7 (noting that in Rembrandt’s sketches and etchings, there is a “minimum of lines”—where “one might almost say that nothing appears on the paper”—yet the stroke is “filled with the viewing or the feeling” of the whole movement).

[73] *See* CONSTANTIJN HUYGENS, MIJN JEUGD [VITA PROPRIA] (MY YOUTH) 84–87 (C.L. Heesakkers ed. & trans., Em. Querido’s Uitgeverij 1987) (written c. 1629–31) (praising the young Rembrandt van Rijn for the emotional force and inward expressiveness of his figures, emphasizing psychological truth over polish or finish).

[74] *See id.* at 85 (“Were these teachers now set beside their pupils, they would experience the same embarrassment as those who once presumed to teach Vergil poetry, Cicero rhetoric, and Archimedes mathematics.”) (“*Zou men deze leermeesters nu confronteren met hun leerlingen, dan zouden zij dezelfde schaamte voelen als de leraren gevoeld zullen hebben die het eerste onderricht in de dichtkunst gaven aan Vergilius, in de retorica aan Cicero en in de wiskunde aan Archimedes*.”).

[75] SCHWARTZ, *supra* note 71, at 143 (“If any single work symbolizes Rembrandt’s new status in the world, it is the Anatomy lecture of Dr. Nicolaes Tulp.”).

only which choices were made, but how and why they were made over time. For this reason, signature-style is relatively stable[76] and costly to abandon.

Art theory has long treated this distinction as foundational. Bellori condemned resemblance without ideational grasp;[77] Winckelmann insisted that artists imitate principles rather than models.[78] René Girard’s work explains why signature-styles become vulnerable once they succeed: imitation targets not form but socially validated value.[79]

In art it is difficult to say that a work has surpassed the work that was the objective of *aemulatio*,[80] but one can strive for this. And if it is recognized by the public, the result can be the birth of a signature-style. Signature-style occupies a middle ground. It is neither a free-floating idea nor a single protected work. It is an emergent expressive pattern that operates, in practice, as an author-specific identifier.

## C. Surrogate-Style

Mirror-neuron research indicates a neural substrate for action recognition and motor resonance.[81] However, this is not a hard-wired compulsion to imitate; imitation in humans remains selective, mediated, and norm governed.[82] There

---

[76] Meyer Schapiro, Theory and Philosophy of Art: Style, Artist, and Society (George Braziller, Inc., 1994) 51–52 (by tracing works across time and context and correlating stylistic variation with broader cultural and historical conditions, art historians explain changes in style and particular formal traits; such analysis also reveals recurring stages and processes in the development of individual and collective forms).

[77] Bellori, *supra* note 10, at 57–62.

[78] Winckelmann, *supra* note 2, at 21

[79] Deceit, Desire, and the Novel, *supra* note 10, at 1–10.

[80] Winckelmann refers to Michelangelo who allegedly said: “He who constantly follows others will never surpass them, and he who can create nothing of his own will make poor use of the skills of others.” Winckelmann, *supra* note 2, at 23.

[81] *Scientists Discover That the Brain Responds to Others’ Actions As If They Were Its Own*, EurekAlert! (Sep. 18, 2025), https://www.eurekalert.org/news-releases/1100105 [https://perma.cc/HG42-9AWH].

[82] Deceit, Desire, and the Novel, *supra* note 10, at 3, 9 (distinguishing between external mediation, where the model is distant or unattainable; and internal mediation, where the model is close and leads to competition. Both external and internal mediation are norm-governed, because the choice of models, the scope of imitation, and the boundaries of rivalry are all regulated by social

may not be a biological compulsion to imitate, but Girard’s work suggests that there are strong psychological forces driving imitation, often operating outside the imitator’s awareness. The French philosopher’s central claim, first articulated in 1961 in “Deceit, Desire, and the Novel,” is that humans desire according to the desire of others;[83] imitation is a triangular process, from subject to model to object.[84] Artists do not imitate styles because of formal beauty alone, but because a model (master, canon, market, institution) confers value on that style.

Enter AI that generates surrogate-style. This is not the continuation of an artistic lineage.[85] AI models recombine stylistic markers statistically.[86] The result is a functional substitute for a signature-style, raising distinct concerns for the human artists. According to Girard, copying a style while claiming independence is self-deception.[87] The more “original” a signature-style appears, the more violently it will be mimetically reproduced.[88] This is not homage, but appropriation.

---

hierarchies, legitimacy constraints, and sanction mechanisms); *id.* at 36 (the subject imitates not everything about the model, but specific objects or attributes that the model appears to value: “As for the child, ‘in order to see himself differently, he attributes to himself the qualities and aptitudes of the model who has fascinated him.’”).

[83] *Id*. at 3.

[84] *Id.* (“These desires do not come spontaneously to a simple man like Sancho. It is Don Quixote who has put them into his head.”); *id.* at 24 (“The triangular structure is no less obvious in social snobbism than it is in love-jealousy. The snob is also an imitator. He slavishly copies the person whose birth, fortune, or stylishness he envies.”).

[85] In contrast to human rivalry, described by Girard. *See* GIRARD, MIMESIS, *supra* note 71, at 242.

[86] Yunha Yeo & Daeho Um, Can AI Recognize the Style of Art? Analyzing Aesthetics Through the Lens of Style Transfer (Apr. 19, 2025) (unpublished manuscript), https://arxiv.org/pdf/2504.14272 [https://perma.cc/DP4C-9QXZ] (showing that in two style transfer algorithms; one based on convolutional neural networks (CNNs), the other on Transformer models, content and style are combined in one output).

[87] DECEIT, DESIRE, AND THE NOVEL, *supra* note 10, at 15 (“He convinces himself that he is thoroughly original.”); *id.* at 16 (“They all defend the same illusion of autonomy to which modern man is passionately devoted.”); *id.* at 46 (“The hero is always trying to convince us that his relationship to the object of desire is independent of the rival.”).

[88] *See* DECEIT, DESIRE, AND THE NOVEL, *supra* note 10, at 15 (“The most fervent imitation is the most vigorously denied”); *id.* at 99, 104 (Girard describes a “contagion” that is so widespread in modern “internal mediation” that

According to Croce, art is the expression of an intuition; there is no gap between inner vision and artistic form.[89] In Croce’s view, art is not imitation of reality, nor communication, nor technical skill: it is expression itself.[90] AI systems generating surrogate-styles are incapable of generating original art. They generate derivatives of derivations. The model is forced into style reconstitution rather than expression. When a user prompts an AI system to generate an image “in the style of” a particular artist, the resulting output exhibits a double absence of originality. First, the prompt itself negates independent creation by expressly anchoring the expressive outcome to a preexisting signature-style. Second, the system can satisfy this instruction only by recombining stylistic features extracted from the artist’s works contained in its training data.

In the United States, AI generated surrogate-styles are ineligible for copyright protection. Ankit Sahni’s Robust Artificially Intelligent Graphics and Art Visualizer (RAGHAV) used neural style transfer to produce images that preserve the content of a base photograph while adopting the stylistic features of a reference work.[91] Applying RAGHAV to his own photograph with Vincent van Gogh’s *The Starry Night* as the style source,[92] and adjusting the degree of transfer,[93] Sahni generated “SURYAST,” without further human modification in 2020. Although he claimed co-authorship with RAGHAV and argued that his selection of the base image, reference style, and transfer parameters constituted creative control reflected in specific compositional and visual features,[94] the Copyright Office’s Review Board rejected registration.[95] It concluded that the work’s

---

models and copies “multiply more and more quickly,” becoming increasingly “abundant and obsessive”).

[89] BENEDETTO CROCE, AESTHETIC AS SCIENCE OF EXPRESSION AND GENERAL LINGUISTIC 13 (Douglas Ainslie, transl. 1909) (“Every true intuition or representation is, also, *expression*.” With representation Croce meant a mental presentation, a formed image in one’s consciousness.).

[90] *Id.* at 21 (“Art is the expression of impressions, not the expression of expressions.”).

[91] Letter from U.S. Copyright Rev. Bd. to Alex P. Garens, Esq., Re: Second Request for Reconsideration for Refusal to Register SURYAST (SR # 1-11016599571; Correspondence ID: 1-5PR2XKJ), at 2 [hereinafter Letter to Alex P Garens].

[92] *Id.* at 7.

[93] *Id.*

[94] *Id.* at 2.

[95] *Id.* at 4.

expressive elements including color palette and spatial arrangement were produced by the system rather than by human conception or execution. RAGHAV was not merely an assistive tool analogous to a camera or editing software,[96] and any protectable authorship resided only in the underlying photograph.[97] In characterizing the age of mechanical reproduction, Walter Benjamin wrote the swan song of the aura—the work’s unique presence in time and space. When a photo is taken, one can argue that at least at that moment the spatial-temporal unity is present.[98] But when an AI generates a surrogate-style, it completely evaporates any remaining aura.

The Board nevertheless recognized that prompting may itself entail creative authorship.[99] Prompts can qualify for copyright protection as literary works,[100] independent of any possible protectability of the images that the AI generated after these prompts. In November 2025, the Shanghai Huangpu District People’s Court explicitly assessed whether a prompt to generate images of paintings was expressive and original.[101] The plaintiff used the prompt on Midjourney, which published the prompts together with the generated image so that others can learn from it.[102] Text-to-image prompts provide Midjourney with semantic guidance and style clues as a textual basis to generate specific images.[103] The plaintiff argued, for example, that the fifth prompt provides Midjourney “with the overall structure, main elements, artistic style, materials and details, scientific context, and main composition of the image through textual semantics, arranged in a specific and orderly manner.”[104] The plaintiff argued that the selection and arrangement of the prompt words demonstrate its intellectual effort and that the prompts went beyond the functional language and possessed original expression.[105]

---

[96] *Id.* at 8.

[97] Letter to Alex P Garens, *supra* note 91, at 8.

[98] Walter Benjamin, *The Work of Art in the Age of Mechanical Reproduction*, *in* ILLUMINATIONS 217, 221 (Hannah Arendt ed., Harry Zohn trans., Schocken Books 1969), https://web.mit.edu/allanmc/www/benjamin.pdf [https://perma.cc/SF7Q-JYRG].

[99] Copyright Registration Guidance: Works Containing Material Generated by Artificial Intelligence, 88 Fed. Reg. 16190, 16192 n.27 (Mar. 16, 2023); *see also* Mark A. Lemley, *How Generative AI Turns Copyright Upside Down*, 25 COLUM. SCI. & TECH. L. REV. 21, 25 (2024).

[100] Letter from U.S. Copyright Rev. Bd. to Tamara Pester, Esq., Re: Second Request for Reconsideration for Refusal to Register Théâtre D’opéra Spatial (Correspondence ID 1-5T5320R; SR # 1-11743923581) (Sept. 5, 2023) at 7 (“The Board acknowledges that the process of prompting can involve creativity—after all, ‘some prompts may be sufficiently creative to be protected by copyright’ as literary works.”).

[101] Chengdu Cultural Commc’n Co., Ltd. v. [Redacted], Hu 0101 Min Chu No. 14775 (Shanghai Huangpu Dist. People’s Ct. Nov. 6, 2025) (China) (unofficial translation), https://blog.iusmentis.com/wp-content/uploads/2026/01/china-vonnis-auteursrecht-prompt.pdf [https://perma.cc/VK4V-XF48].

[102] *Id.*

The Court emphasized that creativity was required not merely laboriousness.[106] This contrasts the Beijing Internet Court in 2023 in *Li v. Lui* which for the first time accepted the copyright eligibility of an AI generated image, seemed to suggest otherwise.[107]

The Shanghai Court qualified the six sets of prompts as “essentially instructions or descriptions to guide the AI in generating specific images, including:

> Artistic style “Art Nouveau style” and “by Alphonse Maria Mucha,” the main elements include “Aquamarines Stygiomedusa gigantea" (Giant Aquamarine Stygian Jellyfish), “Turquoise Butterfly,” “Lapislazuli Butterfly,” “Amethyst gem tree,” “the emerald Ganoderma scene,” and “Brocadecarp in Black Opal,” the material “Papyrus,” the details include “Ancient hand-painted manuscripts,” “Intricate,” “elaborate,” “Rich and detailed texture,” and “Gorgeous gold inlaid wooden picture frame,” the scientific context included “Biological notes,” “Notes for organisms,” “Encyclopedia of plants,” “interpretative statement,” “biophysical analysis,” and “A detailed explanation of plants,”

---

[103] *Id.*

[104] *Id.*

[105] Edward Lee, *Prompting Progress: Authorship in the Age of AI*, 76 FLA. L. REV. 1445, 1507 (2024).

[106] *Chengdu Cultural Commc’n Co.*, Hu 0101 Min Chu.

[107] This is important to underline. *Li v. Liu*, the case where the Beijing Internet Court for the first time accepted that an AI-generated image could be eligible for copyright protection, seemed to be inspired by the sweat of the brow doctrine, which is incompatible to the generally recognized copyright doctrinal *acquis*. Friedmann, *Sweat and Subjectivity Copyright Impulses*, *supra* note 11, at 209.

> and the main composition included “Mirror symmetry” and “Central composition.”[108]

The Court held that “although they contain various elements, these elements are simply listed without grammatical or logical connections, failing to form a language expression with an inherent structure; the keyword groups are in a disordered combination, lacking both structural progression and a narrative sequence.”[109] Professor Lee advanced the view that, even absent original creation at the level of individual components, copyright protection may properly rest on the author’s creative selection and arrangement of those components.[110]

In 2025, the Ultraman case at the Hangzhou Internet Court,[111] demonstrates clearly how generative AI can extract style. The plaintiffs, Tsuburaya, a Japanese media franchise and rights holder of the copyright and trademarks over Ultraman (Ultra hero, etc.)[112] alleged both copyright infringement and unfair competition for training a Low-rank adaptation (LoRA) model to generate images in the style of Ultraman, a superhero character with different incarnations.[113] This is because the defendant used a LoRA model to enable precise stylistic and character-feature learning from a limited image set,[114] while it generated images that closely resembled the Ultraman character.[115]

---

[108] *Chengdu Cultural Commc’n Co.*, Hu 0101 Min Chu.

[109] *Id.*

[110] Friedman, *Sweat and Subjectivity Copyright Impulses*, *supra* note 11107, at 214.

[111] *Users Generate Ultraman Infringing Pictures. Should the AI Platform Be Responsible? The Judgment Analysis of Hangzhou Internet Court is Here!* (用户生成奥特曼侵权图片，AI 平台要担责？杭州互联网法院判决解析来了！) HANGZHOU INTERNET CT. (Feb. 10, 2025), https://mp.weixin.qq.com/s?__biz=MzU4NzExNTkyMQ==&mid=2247507667&idx=1&sn=c524cc81dff2bf48a3469f94173fa8b7 [https://perma.cc/7ZHK-2H84].

[112] *Ultra Heroes: Hero Encyclopedia,* TSUBURAYA, https://tsuburaya-prod.com/heroeslist [https://perma.cc/B6VT-D7TM].

[113] A LoRA model enables precise stylistic and character-feature learning from a limited image set. *See* Artur Kasymov et al., AutoLoRA: AutoGuidance Meets Low-Rank Adaptation for Diffusion Models 1 (Oct. 4, 2024) (unpublished manuscript), https://arxiv.org/pdf/2410.03941 [https://perma.cc/R32H-BGWX] (LoRA utilizes a small number of context examples to adapt the model to a specific domain, character, style, or concept.).

LoRA can be deployed without modifying the base diffusion model, since it freezes the pre-trained model weights and injects trainable low-rank matrices into each layer instead of updating the original parameters.[116] It demonstrates that style extraction can be parameterized and modularized, and signature-style can be operationalized as a transferable weight-update.

Beside decreasing the efficacy of the incentive mechanism of copyright, replacing human artists, diluting and plateauing human culture,[117] AI-systems generating images can have an additional negative aesthetical impact: cultural bias,[118] beauty bias,[119] spectacle bias,[120] saturation/contrast bias,[121] symmetry/order bias,[122] and kitsch bias.[123] AI-systems encode these biased standards, normalizing certain appearances while marginalizing others.[124]

---

[114] *Id.*

[115] Aaron Wininger, *Hangzhou Internet Court: Generative AI Output Infringes Copyright*, CHINA IP L. UPDATE (Feb. 10, 2025), https://www.chinaiplawupdate.com/2025/02/hangzhou-internet-court-generative-ai-output-infringes-copyright/ [https://perma.cc/WXX7-6USE] (LoRA makes the generation of outputs that consistently resemble Ultraman’s visual identity (helmet shape, body proportions, color layout, pose grammar)).

[116] Edward J. Hu et al., LoRA: Low-Rank Adaptation of Large Language Models 1 (June 17, 2021) (unpublished manuscript), https://arxiv.org/pdf/2106.09685, [https://perma.cc/R7XM-FJP3] (“Instead of updating the full model weights, LoRA freezes the pre-trained parameters and introduces low-rank matrices that are added to the weight updates during training.”).

[117] Friedmann, *Copyright as Affirmative Action*, *supra* note 57, at 1–2; Erik Hoel, *Welcome to the Semantic Apocalypse*, THE INTRINSIC PERSP. (Mar. 27, 2025), https://www.theintrinsicperspective.com/p/welcome-to-the-semantic-apocalypse [https://perma.cc/PYL9-FH2H] [hereinafter Hoel, *Welcome to the Semantic Apocalypse*] (“Many people are reporting that their mental relationship to art is changing; that as fun as it is to Ghibli-fy at will, something fundamental has been cheapened about the original.”); *see also* Chayka, *supra* note 31 (“A.I. is a technology of averages: large language models are trained to spot patterns across vast tracts of data; the answers they produce tend toward consensus, both in the quality of the writing, which is often riddled with clichés and banalities, and in the calibre of the ideas.”).

## D. WHY THE DISTINCTION IS DISPOSITIVE

Artists should have some control over their signature-styles;[125] to avoid the generation of unauthorized surrogate-styles which can cause important problems for artists,[126] and society at large.[127] Distinguishing style, signature-style, and surrogate-style avoids false doctrinal dilemmas. Protecting signature-style does not require protecting style *simpliciter*. Nor does rejecting surrogate-style entail freezing artistic vocabularies or suppressing legitimate imitation.

---

[118] Alexandre Declos, *AI and Aesthetic Bias*, J. AESTHETICS & ART CRITICISM 1, 3–4 (published online Apr. 23, 2026) https://academic.oup.com/jaac/advance-article/doi/10.1093/jaac/kpag027/8661496?login=false [https://perma.cc/VF3Q-6BRL].

[119] *Id.* at 4.

[120] *Id*.

[121] *Id.* at 4–5.

[122] *Id.* at 6.

[123] *Id.* at 7–8.

[124] Declos, *supra* note 118, at 3.

[125] This article is not about the styles of signatures, but signature-style. *See Egon Schiele: The Complete Works Online*, KALLIR RSCH. INST., https://egonschieleonline.org/overview/signatures [https://perma.cc/AZM4-SQ77].

The decisive factor here is whether a pattern functions, in practice, as an author-specific identifier, and whether its systematic reproduction operates as a market substitute for the author’s expressive presence.

## III. COPYRIGHTABILITY OF SIGNATURE-STYLE

This Part considers whether an artist’s signature-style may constitute copyrightable original expression when recurring, author-specific expressive choices create a publicly recognizable pattern across a defined oeuvre.

Although copyright excludes ideas, techniques, and generalized stylistic conventions,[128] protection may arise where the distinctive selection and arrangement of expressive elements function as an identifiable expressive signature. The analysis therefore revisits merger, scènes à faire, and fair use in view of generative systems capable of extracting and reproducing such patterns at scale, arguing that AI training and output form a continuous expressive process that challenges conventional boundaries between public-domain spillover and author-linked expression.

---

[126] Friedmann, *Copyright as Affirmative Action*, *supra* note 57, at 1; *see also* TECHNICALLY LEGAL PODCAST, *Copyright Law & AI: Is Training AI With Other’s Data Fair Use – Mark Lemley (Stanford Law)*, at [17:06] (YouTube, Jan 15, 2024), https://www.youtube.com/watch?v=NMws1UEY4BA [https://perma.cc/GCM3-VSXP] (“What I am interested in, kind of learning from this, and then creating something new, and that is what copyright wants to encourage. I will note that won’t always be true, right? If I decide to sort of train a Taylor Swift bot, and I train it only on Taylor Swift songs, and I had it make new music, it might make new music that seems pretty similar to a Taylor Swift song, that could end up being a problem.”); Matthew Sag, *Copyright Safety for Generative AI*, 61 HOUS. L. REV. 295, 310 (2023) [hereinafter Sag, *Copyright Safety for Generative AI*] (observing that generative AI may erode artists’ economic and copyright-adjacent interests via “predatory style transfer,” which Sag described as the deliberate reproduction of uncopyrightable stylistic attributes that, in combination, are associated with a specific author).

[127] Fair use is supposed to balance the “progress of Science and useful Arts” against the commercial interests of individual authors, especially as generative AI provide new opportunities for the public to generate artists’ styles. *See Fair Use and the Origin of AI Training*, *supra* note 30, at 20 (“[T]he role that fair use plays in striking a balance between copyright holders’ legitimate interests and accommodating technological innovation in the United States.”).

[128] 17 U.S.C. § 102(b) (“In no case does copyright protection for an original work of authorship extend to any idea, procedure, process, system, method of operation, concept, principle, or discovery.”); *see also* Danny Friedmann, *Copyright Office as Pivot Between Copyright Holders and AI-Service Providers*, KLUWER COPYRIGHT BLOG (May 15, 2024),

## A. COPYRIGHTABLE ORIGINAL EXPRESSIVE STYLE

A temporary monopoly such as copyright is a government intervention in the marketplace.[129] In the United States, the main justificatory theory of copyright is utilitarianism.[130] Thus, the idea is that society is better off with protecting author’s works, so that some authors would be incentivized to create works, and some to create more works.

Machines cannot be incentivized in the same sense as human authors because incentives presuppose psychological needs, intention, and normative agency which computational systems lack, at least at this moment. While humans respond to expected rewards such as income, reputation, or expressive fulfillment, a machine merely optimizes according to programmed objectives or training

---

https://legalblogs.wolterskluwer.com/copyright-blog/copyright-office-as-pivot-between-copyright-holders-and-ai-service-providers/ [https://perma.cc/7NLL-LCTL] (holding that “copyright protection for style would be inconsistent with section 102(b)’s idea/expression dichotomy.”).

[129] Mark A. Lemley, *Faith-Based Intellectual Property*, 62 UCLA L. REV. 1328, 1331 (2015).

[130] ROBERT P. MERGES, JUSTIFYING INTELLECTUAL PROPERTY 94 (2011) (“[T]he United States is the home of a utilitarian brand of IP law; in Europe a rights-based, natural law vision predominates.”).

signals without experiencing benefit or motivation.[131] Therefore, machines do not intent anything.[132]

The Office gives guidance on the requirement of human authorship: “[t]he U.S. Copyright Office will register an original work of authorship, provided that the work was created by a human being.”[133] In *Burrow-Giles Lithographic v. Sarony*, the Court distilled the same requirement from the Constitution’s use of the word ‘authors.’[134] The Court defined ‘author,’ in a constitutional sense, to mean ‘he to whom anything owes its origin; originator; maker.’[135]

In 2025, the District of Columbia Circuit decided in *Thaler v. Perlmutter*, finding that Stephen Thaler’s Creativity Machine cannot be recognized as author of a copyrighted work, “because the Copyright Act of 1976 requires all eligible work to be authored in the first instance by a human being.”[136] . The judiciary’s analysis constructs a biological prerequisite for authorship, situating the author within the specific physical and social lifecycle of the human condition.[137] In other words, there needs to be a link between the human author and the work.

---

[131] RICHARD S. SUTTON & ANDREW G. BARTO, REINFORCEMENT LEARNING: AN INTRODUCTION 57 (2d ed. 2018) (defining reward as a scalar signal and the agent’s objective as maximizing cumulative reward). In contrast, humans experience utility and motivation; Abraham H. Maslow, *A Theory of Human Motivation*, 50 PSYCH. REV. 370, 394 (1943) (proposing a hierarchy of intrinsic human needs: “There are at least five sets of goals, which we may call basic needs. These are briefly physiological, safety, love, 'esteem, and self-actualization. In addition, we are motivated by the desire to achieve or maintain the various conditions upon which these basic satisfactions rest and by certain more intellectual desires.”).

[132] Thaler v. Perlmutter, 130 F.4th 1039, 1046 (D.C. Cir. 2025) [hereinafter *Thaler II*] (“Machines lack minds and do not intend anything.”).

[133] U.S. COPYRIGHT OFF., COMPENDIUM OF U.S. COPYRIGHT OFFICE PRACTICES § 306 (3d. ed., 2021), 7–8; *id.* at § 313.2, 31–22 (“To qualify as a work of ‘authorship’ a work must be created by a human being.); *see also* Burrow-Giles Lithographic Co. v. Sarony, 111 U.S. 53, 58 (1884) (“Works that do not satisfy this requirement are not copyrightable.”).

[134] *Burrow-Giles Lithographic*, 111 U.S. at 58.

[135] *Id.*; Feist Publ’ns, Inc. v. Rural Tel. Serv. Co., 499 U.S. 340, 346 (1991).

[136] *Thaler II*, 130 F.4th at 1041.

[137] *Id.* at 1045–48 (The Court argues that the statutory architecture of the Copyright Act reveals human attributes: lifespan and mortality (17 U.S.C. § 302(a)); family and lineage (§ 203(a)(2)); identity and presence (§ 204(a) and § 104(a)); property ownership; capacity for intention (§ 101 “joint work”). In

In May 2025, Stephen Thaler submitted a petition for writ of certiorari to the Supreme Court asking “[w]hether works outputted by an AI system without a direct, traditional authorial contribution by a natural person can be copyrighted.”[138] Until the Supreme Court makes a decision on this, *Thaler v. Perlmutter* is the law of the land, and human authorship is a prerequisite for copyright eligibility.[139]

Long before the personality theory of copyright, implicitly, resurfaced in *Thaler v. Perlmutter*,[140] Justice Holmes in *Bleistein v. Donaldson Lithographing Co.* demonstrated the relevance of personality for copyright: “Personality always contains something unique. It expresses its singularity even in handwriting, and a very modest grade of art has in it something irreducible which is one man’s alone.”[141]

If a style includes expressions of ideas[142] that are original,[143] and that were fixed in a tangible medium of express,[144] it is eligible for copyright protection if one

---

contrast, AI is an inert instrument that needs to be activated or directed by a human; it lacks Mens Rea (guilty mind)).

[138] Petition for Writ of Certiorari, *Thaler*, No. 25-449 (U.S. filed Oct. 9, 2025).

[139] *Thaler II*, 130 F.4th at 1041.

[140] *Id.*

[141] *Bleistein*, 188 U.S. at 250.

[142] Excluding any idea, procedure, process, system, method of operation, concept, principle, or discovery from copyright protection. 17 U.S.C. § 102(b); In *Mannion v. Coors*, Judge Kaplan observed that the idea–expression distinction largely breaks down for visual works: unlike literary media, where the problem is one of line-drawing, photography resists the distinction altogether because the conceptual categories of “idea” and “expression” are ill-suited to visual subject matter. *See Mannion*, 377 F. Supp. 2d at 457–58 (S.D.N.Y. 2005).

[143] *Feist Publ’ns*, 499 U.S. at 346 (“The Court explained that originality requires independent creation plus a modicum of creativity.”).

[144] 17 U.S.C. § 102(a).

of the following limiting principles does not apply: merger,[145] scènes à faire,[146] and fair use.[147] The doctrines of merger[148] and scènes à faire are arguably not applicable to signature-style, since a single plot may be rendered in a wide range of idiosyncratic styles. The central question, then, is whether the unauthorized use of copyrighted paintings to train text-to-image and multimodal models constitutes fair use.

In 2009, 8 years before the “Attention is All You Need” paper was published,[149] which introduced the architecture of models that revolutionized generative AI, Professor Samuelson provided an extra dimension of policy-relevant clusters to the four-factor fair use analysis,[150] that could be partly applied in the case of signature-style/surrogate-style. The “transformative adaptation” cluster is covering the recasting of expression of criticism from the illustrative purposes clause of § 107,[151] as an expression of artistic imagination.[152] An example is *Blanch v. Koons*, where an appropriation artist’s use of a fashion photograph in a collage was found fair because it had an “entirely different purpose and meaning” and was intended for a “broader public interest.”[153] The Second Circuit deemed the collage transformative because defendant used the photograph as “raw material” in the furtherance of distinct creative or communicative objectives.[154] In *Blanch*, the market effect of the use upon the potential market for the copyrighted work was marginal.[155] For AI generated art, the question is whether the new image merely exploits the “creative virtues”[156] of the original artist or uses it as raw material for a new aesthetic message.[157] In case of a generated surrogate-style there is precisely no new aesthetic message, and it merely supersedes the signature-style.[158]

---

[145] Pamela Samuelson, *The Story of Baker v. Selden: Sharpening the Distinction Between Authorship and Invention*, INTELL. PROP. STORIES, 34-36 (2005); Pamela Samuelson, *Reconceptualizing Copyright’s Merger Doctrine*, 63 J. OF THE COPYRIGHT SOC’Y OF THE U.S.A. (forthcoming) (manuscript at 1) [hereinafter Samuelson, *Reconceptualizing Copyright’s Merger Doctrine*].

[146] Walker v. Time Life Films, Inc., 615 F. Supp. 430, 436 (S.D.N.Y. 1985) (“[S]cenes a faire incidents, characters or settings which, as a practical matter, are indispensable or standard in the treatment of a given topic are not protected.”); Walker v. Time Life Films, Inc., 784 F.2d 44, 50 (2d Cir. 1986) (“‘[S]cenes a faire,]’ that is, scenes that necessarily result from the choice of a setting or situation.”).

[147] 17 U.S.C. § 107.

[148] *See supra* Part III.

[149] Ashish Vaswani et al., Attention Is All You Need (Aug. 2, 2023) (unpublished manuscript), https://arxiv.org/pdf/1706.03762 [https://perma.cc/F9AN-Y879].

[150] These policy-relevant clusters include the promotion of free speech and expression; authorship; learning, access to information, truth telling or truth seeking, competition, technological innovation, and the privacy and autonomy interests of users. Pamela Samuelson, *Unbundling Fair Uses*, 77 FORDHAM L. REV. 2537, 2541 (2009) [hereinafter Samuelson, *Unbundling Fair Uses*].

[151] 17 U.S.C. § 107 (listing “criticism, comment, news reporting, teaching (including multiple copies for classroom use), scholarship, or research” as illustrative fair-use purposes).

[152] Samuelson, *Unbundling Fair Uses*, *supra* note 150, at 2553.

The cluster of “customary authorial uses” focuses on acts that are “reasonable and customary” within authorial communities.[159] Society must indeed provide some “breathing room” for authors to engage in acts of copying that are essential to the life of authorship. Artists sketching the work of others who inspire them or taking notes to analyze an earlier author’s style should be allowed to do so,[160] but users that generate surrogate-styles, by definition, use image-generators for slavish imitations only.[161]

Samuelson also points to the “free speech and expression” cluster which protects uses that mediate tensions between copyright and the First Amendment, specifically through parody, satire,[162] and critical commentary.[163] If an AI is prompted to generate an image in an artist’s style to lampoon that artist or comment on the social significance of their work, it would fall within this cluster. But this is not, by definition, the case with surrogate-style.

[153] Blanch v. Koons, 467 F.3d 244, 253–254 (2nd Cir. 2006).

[154] *Id.* at 253.

[155] *Id.* at 258.

[156] *Id.* at 252.

[157] *Id.* at 253.

[158] For AI-generated art, this cluster would weigh against or in favor of the defendant depending on whether the new image merely “exploits the creative virtues” of the original artist or uses it as raw material for a new aesthetic message. In case of generated surrogate-style there is precisely no new aesthetic message. *See also* Andy Warhol Found. for the Visual Arts, Inc. v. Goldsmith, 598 U.S. 508, 529 (2023) (“The degree of transformation required to make “transformative” use of an original must go beyond that required to qualify as a derivative.”).

[159] Samuelson, *Unbundling Fair Uses*, *supra* note 150, at 2541 (“Whether the defendant's use was reasonable and customary in her field of endeavor.”).

[160] *See supra* Part II.

[161] This does not fall within the categories of *translatio, imitatio*, and *aemulatio*. *See supra* Part II.

## B. INPUT-OUTPUT FLOW OF CONTINUITY

Samuelson argued that copying for purposes of analysis, indexing, or extraction of factual or functional information—rather than expressive enjoyment—is a non-consumptive use which does not substitute for the original work and therefore strongly favors fair use.[164] In 2021, Professor Lemley applied this reasoning to machine learning and generative AI.[165] He argued that training does not serve as a market substitute for the originals, and that it should fall comfortably within fair use.[166] However, one can argue that functionally the training does serve as a market substitute in a qualitatively and quantitatively expanded form of the originals, since the generative AI will immediately, effortlessly and potentially continually be able to churn out countless competing market substitutes.[167]

---

[162] Campbell v. Acuff-Rose Music, Inc., 510 U.S. 569, 580–81 (1994) (“Parody needs to mimic an original to make its point, and so has some claim to use the creation of its victim’s (or collective victims') imagination, whereas satire can stand on its own two feet and so requires justification for the very act of borrowing.”).

[163] Harsh criticism would not disfavor fair use since it is not relevant from the perspective of copyright and market harm. Samuelson, *Unbundling Fair Uses*, *supra* note 150, at 2549 (“Biting criticism may suppress demand for the work being criticized, but, unless it usurps demand for the original, it does not harm the market for the first author’s work in a copyright-significant way.”).

[164] *See id.* at 2543–46 (“Several of the competition-promoting fair use cases involved intermediate copying of protected works in the course of developing noninfringing products.”).

[165] Mark A. Lemley & Bryan Casey, *Fair Learning*, 99 TEX. L. REV. 743, 748–53. (2021).

[166] *Id.* at 748–50.

[167] *See also* Kadrey v. Meta Platforms, Inc., No. 23-cv-03417-VC, slip op. at 1–2 (N.D. Cal. June 25, 2025) (Judge Vince Chhabria clarified that LLM training is dramatically different from humans reading texts: “People can prompt generative AI models to produce these outputs using a tiny fraction of the time and creativity that would otherwise be required.”)

Professor Sag also applied the idea of non-expressive use to fair use in times of generative AI.[168] The argument used is that LLMs do not read, understand, or enjoy works; they process tokens statistically.[169] Because the system does not apprehend expressive meaning in the human sense, training does not constitute expressive consumption. Sag argues that, provided safeguards against memorization are in place, generative AI severs the expressive continuity between training data and outputs.[170] Processes of decomposition, abstraction, compression, and recombination, models internalize only latent features and statistical associations rather than retaining fragments of protected expression.[171] So the resulting outputs constitute newly reconstituted, pseudo-expressive artifacts rather than traceable reproductions of the original works.[172] Nielsen also suggests that infringement analysis should focus on the images produced by generative AI, rather than on the images copied for training, when the technology is used to replicate an artist’s style.[173] This framing, however, underestimates the

---

[168] *See* Matthew Sag, *Fairness and Fair Use in Generative AI*, 92 FORDHAM L. REV. 1887, 1907 (2024) [hereinafter Sag, *Fairness and Fair Use in Generative AI*]. (“Gathering and preprocessing the training data usually involves copying, but the training process through which the model “learns” from the data is not copying in any legally cognizable sense.”); *see also* Katherine Lee et al., *Talkin’ ’Bout AI Generation: Copyright and the Generative-AI Supply Chain*, 72 J. COPYRIGHT SOC’Y 251, 372 (2025) (“there is a solid non-expressive-use argument that training datasets are fair, as long as they are only used as inputs to training nongenerative-AI models.”).

[169] *See* Sag, *Fairness and Fair Use in Generative AI*, *supra* note 168, at 1908 (“Second, Generative AI models typically learn from the training data at an abstract and thus uncopyrightable level.”).

[170] Sag, *Copyright Safety for Generative AI*, *supra* note 126, at 295–96 (arguing that so long as precautions are taken to prevent memorization, “the link between the training data and the output of generative AI is attenuated by a process of decomposition, abstraction, and remix . . . [because] these models ‘learn’ latent features and associations within the training data; they do not memorize snippets of original expression from individual works”); *id.* at 316–18 (asserting that the “process of abstraction, compression, and reconstitution breaks the connection between the original expression in the model inputs (i.e. the training data) and the pseudo-expression in the model outputs (i.e. the new images)”).

[171] *Id*. at 296.

[172] *Id*. at 318.

[173] David Lane Nielsen, *The Protection of “Style” Under Copyright and its Application to Generative Artificial Intelligence*, 74 EMORY L.J. 1009, 1013 (2025) (“A theory that

structural continuity between training and generation. Surrogate-style does not arise at the output stage in isolation; it is the downstream manifestation of a prior process in which a signature-style has already been extracted, internalized, and operationalized through training.[174] Therefore, the resulting images cannot be meaningfully disentangled—either technically or normatively—from the copying that makes such stylistic substitution possible in the first place.

These arguments are often presented as doctrinally neutral, yet they function in practice as apologetics. They are framed against the backdrop of copyright’s existing structure, seeking to absolve the large-scale, unauthorized ingestion of protected works as a precondition for model performance.

However, Lemley argued that if an AI-generated image is independently created it is not infringing.[175] One can argue that surrogate-style lacks originality twice over: first because the prompt disclaims it, and second because the machine can produce style only by mining the expressive past of others. Aside from the training on copyrighted works without authorization (or with authorization)[176]

---

has not been addressed, however, is that the images produced by generative AI, rather than the images copied for training, may infringe when generative AI is used to copy an artist’s style.” This account arguably draws too sharp a line between training and generation. In cases of surrogate-style, the expressive features reproduced at the output stage presuppose the prior extraction of a signature-style during training and therefore cannot be treated as normatively independent from that copying.).

[174] Stefan Feuerriegel et al., Generative AI 2 (Sept. 13, 2023) (unpublished manuscript), https://arxiv.org/pdf/2309.07930 [https://perma.cc/CS2Z-5WZ6] (AI models are “capable of generating seemingly new, meaningful content . . . from training data.”); *id.* at 3 (extraction takes place when “generative modeling . . . is instantiated with a machine learning architecture (e.g., a deep neural network) and, therefore, can create new data samples based on learned patterns.”); *id.* (internalizing happens when “a generative AI system encompasses the entire infrastructure, including the model, data processing, and user interface components.”); *id.* at 8 (operationalization is when “generative AI systems situated in organizations . . . deliver value by solving dedicated business problems and addressing stakeholder needs.”).

[175] Mark A. Lemley, *How Generative AI Turns Copyright Upside Down*, 25 COLUM. SCI. & TECH. L. REV. 21, 37 (2024) (“We have largely ignored the fact that independent creation is not infringing in recent copyright cases; essentially all modern cases assume access and turn on whether there is sufficient similarity between the plaintiff’s and defendant’s work.”).

[176] The Swiss AI Initiative demonstrated that it is possible to train an LLM exclusively on works that are licensed or in the public domain. *See* Florian Meyer & Mélissa Anchisi, *A Language Model Built for the Public Good*, ETH

which makes “independently created” impossible, research in 2025 by Ahmed and others shows that at the output site, memorization of in-copyright books in open-weight LLMs is far more significant than previously understood; in some cases, memorization is so extensive that it is straightforward to extract long-form (parts of) books from models like Llama 3.1 70B.[177] “Taken together, our work highlights that, even with model- and system-level safeguards, extraction of (in-copyright) training data remains a risk for production LLMs.”[178] The question that now needs to be answered is whether text-to-image models and diffusion models cope with a similar problem.

This might shed a new light on *Andersen*: Did the diffusion process involve compressed copies of images, as the plaintiffs allege, or only mathematical equations and algorithms to capture concepts from the Training Images, as the defendants assert?[179]

Although Ahmed and his coauthors examine text-based LLMs, their findings directly undermine the empirical premises that have been used to justify unlicensed training of image-generation systems.[180] If LLMs demonstrably

---

ZÜRICH (July 9, 2025), https://ethz.ch/en/news-and-events/eth-news/news/2025/07/a-language-model-built-for-the-public-good.html [https://perma.cc/4BRX-34U4].

[177] Ahmed Ahmed et al., Extracting Books from Production Language Models 2 (Jan. 6, 2026) (unpublished manuscript), https://arxiv.org/pdf/2601.02671 [https://perma.cc/287G-3VJ7]; *see also* Gowthami Somepalli et al., Diffusion Art or Digital Forgery? Investigating Data Replication in Diffusion Models (Dec. 12, 2022) (unpublished manuscript), https://arxiv.org/pdf/2212.03860 [https://perma.cc/H3BB-FEV4] (A study indicate that AI image generators reproduce copyrighted training materials in approximately 1.8 percent of cases, with prompts requesting specific artistic styles posing the greatest risk of infringing outputs).

[178] Ahmed et al., supra note 177, at 1.

[179] Andersen v. Stability AI Ltd., 700 F. Supp. 3d 853, 865 (N.D. Cal. 2023) (order on motions to dismiss and strike) (“Defendants . . . claim that the “compressed copies” allegations are contradicted by plaintiffs’ descriptions of the diffusion process in the Complaint. Those descriptions admit that the diffusion process involves not copying of images, but instead the application of mathematical equations and algorithms to capture concepts from the Training Images.”).

[180] David W. Opderbeck, *Copyright in AI Training Data: A Human-Centered Approach*, 76 OKLA. L. REV. 951, 959 (2024) (“The small data portions retained by an ML system are not actual portions of the input training layer itself. Rather, the input layer is decomposed and translated into algorithmic representations that can be thought of as mathematical ‘tokens.’); *id.* at 975

memorize and permit extraction of long-form copyrighted texts—even with safeguards—there is no defensible basis for assuming that image models trained on copyrighted visual works do not similarly retain and re-instantiate protected expression. The risk that Ahmed and coauthors have identified is thus modality-agnostic and could bear directly on the legality of image-model training and surrogate-style output.[181]

Public assessments typically rely on concepts such as authenticity, originality, and intentionality. These categories assume an exclusively human relationship to artistic creation and thereby give rise to both ontological and epistemic tensions concerning authorship and the status of the resulting works.[182]

When a non-consumptive use operates as an extraction phase that enables scalable downstream consumption, it carries clear normative implications. In non-digital contexts, courts have long recognized that intermediate acts, such as mold-

---

(introducing the legal justifications based on these premises, specifically the doctrine of non-expressive use); *id.* at 1009 (discussing the analogy that AI training is equivalent to human learning and citing Curt Levy, President of the Committee for Justice, in a U.S. Copyright Office listening session about copyright and AI training data: “[T]he neural networks at the heart of AI, learn from very large numbers of examples, and at a deep level, it's analogous to how human creators learn from a lifetime of examples. And we don't call that infringement when a human does it, so it's hard for me to conclude that it's infringement when done by AI.”).

[181] Ahmed et al., *supra* note 173, at 6 (noting that this “procedure is model-agnostic and only requires blackbox access,” making it “well-suited to production LLMs,” and leaving the possibility open that text-to-image and diffusion models do not remain exempt from memorization).

[182] *See* Diego Bernaschina, *Visual Art and Artificial Intelligence: Tensions between Ethics, Aesthetics, and Authorship in the Algorithmic Age*, 1 CONTEMP. VISUAL CULTURE & ART 68, 69 (2025) (By contrast, these visual outputs rest on opaque infrastructures marked by nonconsensual data extraction, uncompensated reuse, and precarious labor—practices that undermine automated production’s legitimacy and reveal entrenched structural inequalities.).

making,[183] sampling,[184] or reverse engineering,[185] cannot be evaluated in isolation when their sole purpose is to facilitate market-substituting exploitation.[186] The same logic applies where generative systems extract a signature-style upstream to enable to generate a surrogate-style downstream.

Sag argued that “[m]uch of the anxiety about predatory style transfer would be alleviated if the names of individual living artists were replaced with stylistic markers.”[187] Indeed, to minimize the generation of surrogate-style, the low-hanging fruit is that AI image-generators should eliminate the affordance[188] that allows users to prompt the names of artists associated with a signature-style.

---

[183] One can find intermediate extraction in *Mazer v. Stein*, 347 U.S. 460, 462 (1954) (“One of the respondents created original works of sculpture in the form of human figures by traditional clay-model technique. From this model, a production mold for casting copies was made.”); *see also* Herbert Rosenthal Jewelry Corp. v. Kalpakian, 446 F.2d 738, 740 (9th Cir. 1971) (about bee-shaped jewelry, where molds and functional constraints were discussed); *see also* L. Batlin & Son, Inc. v. Snyder, 536 F.2d 486, 491 (2d Cir. 1976) (mold-based copying is also copying).

[184] Grand Upright Music Ltd. v. Warner Bros. Recs., Inc., 780 F. Supp. 182, 185 (S.D.N.Y. 1991) (sampling is not public-facing consumption, but when it functions as the technical prerequisite for market substitution, the Court refused to treat it as normatively neutral).

[185] Reverse-engineering cases tolerate intermediate copying only to the extent necessary to access unprotected functional elements and only where the resulting product does not substitute for the original’s expressive content; they therefore do not support the view that non-consumptive extraction enabling expressive market replacement is normatively neutral. *See* Sega Enters. Ltd. v. Accolade, Inc., 977 F.2d 1510, 1523–24 (9th Cir. 1992); *see also* Sony Comput. Ent., Inc. v. Connectix Corp., 203 F.3d 596, 599 (9th Cir. 2000).

[186] *Sega Enters.*, 977 F.2d at 1523 (evaluating intermediate acts in isolation is analytically unsound when the ultimate purpose of the work is market-substituting exploitation, referring to the fourth fair use factor of Section 107); *id*. (suggesting that the legality of an intermediate act is inextricably linked to whether the final product usurps or supplants the original work’s market).

[187] Sag, *Copyright Safety for Generative AI*, *supra* note 126, at 341.

[188] JAMES J. GIBSON, THE ECOLOGICAL APPROACH TO VISUAL PERCEPTION 119 (Classic ed., Psychology Press 2015) (Gibson explains that he coined the noun “affordance:” to name something that refers to both the environment and an animal, to stress their complementarity. Here I applied it to an AI-service that was trained on signature-styles to generates surrogate-styles and a user that uses the prompt “in the style of . . . .”).

Nielsen proposed a three-step test to determine whether there is copyright infringement: (1) an artist’s works were used to train a generative AI model that accepts text input; (2) the artist’s name was used in the prompt to produce a new work; and (3) the generated work is substantially similar to the artist’s collective style.[189] On June 3, 2026, a bipartisan bill for the CREATOR Act[190] was introduced to “establish a new federal right that protects visual artists from the unauthorized commercial use and public distribution of AI-generated works that constitute a stylistic impersonation of their art”.[191] This thereby usefully confirms that signature-style raises a distinct legal problem, but addressing it through a narrower, ex post anti-impersonation regime.

The Act creates a federal right, separate from copyright and trademark,[192] only against knowing or deliberate commercial exploitation or public distribution of a stylistic impersonation.[193] It simultaneously preserves exceptions for research, teaching, criticism, parody, satire, news, documentary uses, and incidental resemblance.[194] For general-purpose AI systems, liability depends on intentional configuration and express marketing for named-artist impersonation,[195] while online services receive a DMCA-like notice-and-takedown safe harbor.[196]

By contrast, this Article’s framework is not principally an output-removal model, but a regulated-training and licensing model:[197] it treats the extraction of a publicly recognized signature-style from across an artist’s oeuvre and its conversion into a repeatable generative capability as the central harm. Therefore, it looks upstream to opt-in or statutory licensing, transparency, attribution,[198] and remuneration for AI training and generated surrogate-styles.

---

[189] Nielsen, *supra* note 173, at 1013.

[190] Creative Rights Ensuring Artists’ Technique and Originality are Reserved Act, H.R. 9112, 119th Cong. (2026) [hereinafter CREATOR Act].

[191] *Reps. Van Duyne, Clarke, and Foushee Introduce Bipartisan CREATOR Act to Protect Creators with Visual Artistic Protections*, CONGRESSWOMAN BETH VAN DUYNE (June 3, 2026), https://vanduyne.house.gov/2026/6/reps-van-duyne-clarke-and-foushee-introduce-bipartisan-creator-act-to-protect-creators-with-visual-artistic-protections [https://perma.cc/HQM3-NG54].

[192] CREATOR Act, *supra* note 190, § 2(b)(1).

[193] *Id.* § 3(a).

[194] *Id.* § 4.

[195] *Id.* § 10(11).

[196] *Id.* § 5; *see* Digital Millennium Copyright Act, 17 U.S.C. §§ 512(c)(1)(C), (c)(3), (g).

[197] *See infra* Part V.

However, without mentioning the name of the artist in a prompt, the AI image-generator could still generate in the artist’s style.[199] To avoid such problems, Sag sees a special role for the United States Copyright Office (Office) by maintaining a registry of artists and copyright owners who do not want their names, or the names of their characters, used as style prompts.[200] This Author advocated elsewhere for an even bigger role for the Office.[201] However, an opt-out regime for AI training would invert the default structure of copyright and would lead to a quiet redistribution of rights.[202] It shifts consent, cost, and control from creators to platforms. This shift rewards opacity;[203] entrenches inequality; and converts copyright from an exclusionary entitlement into a monitoring obligation. Opt-in, by contrast, preserves doctrinal coherence, respects authorship, incentivizes transparency, and enables lawful, scalable markets for training data.[204]

---

[198] *See infra* Part IV.A.

[199] *See* Timothy B. Lee & James Grimmelmann, *Why The New York Times Might Win its Copyright Lawsuit Against OpenAI*, ARS TECHNICA (Feb. 20, 2024), https://arstechnica.com/tech-policy/2024/02/why-the-new-york-times-might-win-its-copyright-lawsuit-against-openai/#page-3 [https://perma.cc/ZJ9P-CNC5] (Lee and Grimmelmann called this “the Italian plumber problem,” referring to users of generative AI that use this prompt for generating images of the game character “Super Mario”).

[200] Sag, *Copyright Safety for Generative AI*, *supra* note 126, at 342 (“The Copyright Office could play a useful role by maintaining a registry of artists and copyright owners who do not want their names, or the names of their characters, used as style prompts.”).

[201] AI service providers should provide the Office access to databases of AI-generated outputs to enable comparison with works submitted for copyright registration, and, in turn, the Office should make registered works and author metadata available to AI providers to facilitate licensing for LLM training. In other words: content to be registered minus generation is creation; *see* Friedmann, *Creation and Generation*, *supra* note 39, at 118; *see also* Danny Friedmann, *Copyright Office as Pivot Between Copyright Holders and AI-Service Providers*, KLUWER COPYRIGHT BLOG (May 15, 2024), https://legalblogs.wolterskluwer.com/copyright-blog/copyright-office-as-pivot-between-copyright-holders-and-ai-service-providers/ [https://perma.cc/7NLL-LCTL].

[202] Dmitry Kochetkov, Who Owns the Knowledge? Copyright, GenAI, and the Future of Academic Publishing 1 (Nov. 24, 2025) (unpublished manuscript), https://arxiv.org/pdf/2511.21755 [https://perma.cc/V679-JNND] (“While current doctrine treats AI training as potentially fair use, this paper argues such mechanisms are inadequate and that copyright holders should retain explicit opt-out rights regardless of fair use doctrine.”).

However, AI users could still upload several images of an artist to an AI image-generator and do a style transfer.[205]

The only robust approach would be to permit copyright holders whose visual works have been incorporated into training datasets for text-to-image or other multimodal generative models to demand their removal and, prospectively, to withhold consent for further training through an opt-in regime.

---

[203] Opt-out regimes are opaque because a copyright holder’s wishes remain unknown unless the holder takes the affirmative step of opting out. *See Generative AI and Copyright: Training, Creation, Regulation*, EUROPEAN PARLIAMENT, POLICY DEP’T FOR CITIZENS’ RIGHTS & CONSTITUTIONAL AFFAIRS 120 (July 2025) (the “opt-out model presumes that copying is lawful unless authors embed machine-readable reservations (robots.txt, IPTC, C2PA, etc.). That inversion of the burden effectively treats silence as consent.”).

[204] Celeste Shen, *Fair Use, Licensing, and Authors’ Rights in the Age of Generative AI*, 22 NW. J. TECH. & INTELL. PROP. 157, 177–178 (2024) (proposing a blanket license scheme that would be implemented as an opt-in scheme: “(1) shield AI companies entirely from copyright infringement liability under the fair use doctrine; (2) allow AI companies and copyright authors to freely negotiate the amount of individual compensation; or (3) enact a bright-line policy, a blanket license scheme, to force a fair licensing fee”). Opt-in resonates well with the 3C Rule campaign advocating Consent, Credit, Compensation for visual artists that started in 2017, the year that AI emerged as one of the dominant technologies. Lin Kyi et al., Governance of Generative AI in Creative Work: Consent, Credit, Compensation, and Beyond 2 (Jan. 20, 2025) (unpublished manuscript), https://arxiv.org/pdf/2501.11457 [https://perma.cc/8LXJ-JN3G] (“The 3 Cs–consent, credit, and compensation–were first coined by Monica Boța-Moisin in 2017 . . . prior to the widespread availability of generative AI models, in the context of protecting Indigenous People’s cultural property.”); *see also Consent Credit Compensation: The Legal Literacy Campaign*, CULTURAL INTELL. PROP. RTS. INITIATIVE (2017), https://www.culturalintellectualproperty.com/the-3cs [https://perma.cc/FEJ8-DSW3].

[205] *See supra* Part II.

## C. SIGNATURE-STYLE EMERGING

Sag contended that treating style as an emergent property, discernible only across a body of works, conflicts with the idea-expression dichotomy because it would render abstractions and techniques subject to copyright protection.[206] Sag’s argument assumes that protecting style means protecting generalized techniques or abstractions. That assumption holds for style *simpliciter*, but it would not for signature-style. Signature-style is not a free-floating abstraction. It is a specific, author-linked expressive pattern, empirically identifiable only through a defined oeuvre. Moreover, copyright routinely protects patterns of expression without protecting the underlying techniques, for example, character delineation,[207] musical phrasing,[208] and narrative voice.[209] Signature-style operates at the same level. Sag equates emergent with abstract.[210]

However, many protectable things are emergent across multiple works: fictional characters[211] or television formats.[212] What would be protected is the distinctive expressive selection and weighting of those elements, when combined in a way uniquely attributable to a specific author. This mirrors the selection and arrangement doctrine of *Burrow-Giles Lithographic*,[213] and character and persona protection.[214]

---

[206] Sag, *Copyright Safety for Generative AI*, *supra* note 126, at 342, n.154 (“The notion of copyright protection in style as an emergent property (something that is identified by looking at a series of works) is inconsistent with the idea-expression distinction because it makes abstractions and techniques copyrightable.”).

[207] *See, e.g.,* DC Comics v. Towle, 802 F.3d 1012, 1021 (9th Cir. 2015) (characters like James Bond, Godzilla, and Batman are protected because they retain “unique, protectable characteristics” despite their costumes and depictions evolving over the years).

[208] *See, e.g.,* Skidmore v. Zeppelin, 952 F.3d 1051, 1070, 1075, 1080 (9th Cir. 2020) (en banc) (protection is reserved for the particular original expression, a concrete melody or unique arrangement, rather than the common musical building blocks or conventions of a style).

[209] *See, e.g.,* Anderson v. Stallone, No. 87-0592, 1989 WL 206431, at *6 (C.D. Cal. 1989) (the Court determines that the Rocky characters “constitute expression protected by copyright independent from the story in which they are contained”); *id.* at *8 (the Court notes that the Rocky movies focus on the development and interrelationships of the characters rather than “intricate plots or story lines,” emphasizing that the highly delineated characters themselves are the protected expressive elements).

[210] *See* Sag, *Copyright Safety for Generative AI*, *supra* note 126, at 342, n.154.

[211] *DC Comics*, 802 F.3d at 1021.

[212] Castle Rock Ent., Inc. v. Carol Publ’g Grp., Inc., 150 F.3d 132, 138 (2d Cir. 1998) (citing Twin Peaks Prods., Inc. v. Publ’ns Int’l, Ltd., 996 F.2d 1366, 1372–73,

Sag held that it is also inconsistent with the fact that § 106(1) of the Copyright Act[215] creates rights with respect to works, not groups of works.[216] § 106(1) protects individual works, but infringement may be assessed by reference to recurring expressive features that are instantiated across multiple protected works, where those features function as a stable expressive identifier and are exploited to generate market-substituting surrogate outputs.[217] In addition, there is the right of a collective work, as a subspecies of compilation,[218] which consists of “a number of contributions, constituting separate and independent works in themselves,” assembled into a collective whole.[219]

Sobel’s account is at its strongest when it emphasizes that style is apprehended holistically and is “least susceptible to analytical dissection,”[220] eliciting intuitive judgments that courts and juries recognize even when they cannot articulate their bases.[221] However, his analysis intermittently slides toward

---

1381 (2d Cir. 1993)) (assessing episodic television as an integrated body of expression rather than as a collection of isolated episodes).

[213] *Burrow-Giles Lithographic*, 111 U.S. at 53.

[214] Nielsen, *supra* note 173, at 1044.

[215] 17 U.S.C. § 106(1) (giving the copyright owner the exclusive right “to reproduce the copyrighted *work* in copies or phonorecords”).

[216] Sag, *Copyright Safety for Generative AI*, *supra* note 126, at 342, n.154; *see also* Benjamin L.W. Sobel, *Elements of Style: Copyright, Similarity, and Generative AI*, 38 HARV. J.L. & TECH. 49, 87–88 (2024) (Sobel argues that copyright protects “works,” not oeuvres, what he calls the anti-aggregation principle. However, he also concedes that the boundaries of the work can be manipulated.).

[217] 17 U.S.C. § 106(1).

[218] *Id.* § 103.

[219] *Id.* § 101 (“collective work”).

[220] Sobel, *supra* note 216, at 54, 81 (analytical dissection “obscures style’s overall aesthetic effect” because style should be perceived as a whole rather than a “pile of individual attributes”).

[221] *See id.* at 50, 54, 101 (“Non-experts may lack the vocabulary to describe style, despite being able to ‘know it when they see it.’”).

a reconstructive view of style,[222] suggesting that stylistic similarity can be sufficiently captured through the enumeration of expressive choices, whether by expert testimony or by generative AI systems purpose-built to identify such regularities.[223] “Style may be broken down into discrete elements, but it is fundamentally a gestalt,” seems untenable.[224] If style is genuinely Gestalt in nature, analytical decomposition may illuminate how stylistic coherence arises, but it cannot exhaustively reconstruct the stylistic whole without loss. Treating style as irreducibly holistic for purposes of jury perception, yet functionally reducible for purposes of expert or algorithmic analysis, leaves unresolved whether Gestalt describes a limitation of human articulation or a feature of style’s mode of being.[225] Clarifying that distinction matters doctrinally, particularly once AI enters the analysis, because it determines whether machine-based identification of stylistic patterns corroborates human perception or instead quietly redefines style as an aggregate of separable elements.

Judge Learned Hand in *Nichols v. Universal Pictures Corp.*[226] wrote “[i]t follows that the less developed the characters, the less they can be copyrighted.”[227] It does not address the distinct problem posed by systems that extract and operationalize expressive features across a corpus to reproduce a recognizable authorial signature at scale. Judge Hand’s analysis presupposes that characters may receive protection once they cross a threshold of expressive delineation—a principle later courts made explicit through the “sufficiently delineated character”[228] and “story being told” doctrines.[229] The relevant distinction, then and now, is not between characters and works, but between abstract types and sufficiently expressive embodiments.

---

[222] *Id.* at 75 (“Although it is a gestalt, style is not necessarily *inexpressible*, and one’s ability to catalog the discrete, expressive choices that comprise a style will vary with one’s analytical expertise in the relevant subject matter.”).

[223] *Id.* at 54 (Generative AI “models are purpose-built to identify and reproduce precisely the forms of similarity that are hardest to analyze legally.”).

[224] *Id.* at 74.

[225] *See* Boisson v. Banian, Ltd., 273 F.3d 262, 273 (2d Cir. 2001) (citing Williams v. Crichton, 84 F.3d 581, 590 (2d Cir. 1996) (formulating substantial similarity inquiry as “whether a lay observer would consider the works as a whole substantially similar to one another.”)); Judge Jon Newman of the Second Circuit writes that, while literary works are processed sequentially, “graphic or three-dimensional work[s] [are] created to be perceived as an entirety,” and “one cannot divide a visual work into neat layers of abstraction in precisely the same manner one could with a text.” Jon O. Newman, *New Lyrics for an Old Melody: The Idea/Expression Dichotomy in the Computer Age*, 17 CARDOZO ARTS & ENT. L.J. 691, 698 (1999).

[226] Nichols v. Universal Pictures Corp. 45 F.2d 119 (2d Cir. 1930).

[227] *Id*. at 121.

Nielsen argued that “when infringement of a copyrighted character is alleged, it is not the works or all of the works’ expressive elements combined that are compared for substantial similarity, but one expressive element of each work.”[230] Nielsen is correct that conventional infringement analysis isolates discrete expressive elements and compares them on a work-by-work basis. That methodological choice, however, reflects a limitation of infringement doctrine rather than a complete account of authorship.

Philosophical accounts associated with Immanuel Kant,[231] Georg Wilhelm Friedrich Hegel,[232] and Friedrich Nietzsche[233] conceive creative expression as the outward manifestation of personality unfolding over time. Nietzsche’s notion of life-as-art anticipates the idea of *Gesamtkunstwerk*—not as a single composite work, but as the coherence that emerges across a body of work.[234] Understood this way, signature-style is not located in any isolated expressive element but arises as an emergent property of an author’s oeuvre. It is a recognizable pattern of expression that becomes intelligible only through repetition, variation, and accumulation. Generative AI systems that extract and operationalize such patterns therefore do not merely appropriate individual expressive elements; they reconstruct the expressive unity of authorship itself.

---

[228] *Id.*; *see also* Burroughs v. Metro-Goldwyn-Mayer, Inc., 519 F. Supp. 388 (S.D.N.Y. 1981).

[229] Warner Bros. Pictures, Inc. v. Columbia Broad. Sys., Inc., 216 F.2d 945, 950 (9th Cir. 1954).

[230] Nielsen, *supra* note 173, at 1028.

[231] Kant treats a book as an extension of the author’s person, not merely a commodity. IMMANUEL KANT, THE METAPHYSICS OF MORALS 107 (Mary Gregor ed. & trans., Cambridge Univ. Press 1991) (1797). (“a book is also a mere *discourse* of the publisher to the public, which the publisher may not repeat publicly without having a mandate from the author to do so (*praestatio operae*), and this is a *right against a person*.”).

[232] Hegel grounds property in self-objectification. Expression is not atomistic; it is personality made durable. “As the *immediate* concept and hence also as essential individual, a person has a *natural* existence [Existenz] partly within himself and partly as something to which he relates as to an external world. It is only these things [*Sachen*] in their immediate quality, not those determinations they are capable of taking on through the mediation of the will, which are at issue here in connection with personality, which is itself still in its initial immediacy. Intellectual [geistige] accomplishments, sciences, arts, even religious observances (such as sermons, masses, prayers, and blessings at consecrations), inventions, and the like, become objects [Gegenstände] of contract; in the way in which they are bought and sold, etc., they are treated as equivalent to acknowledged things.” G.W.F. HEGEL, ELEMENTS OF THE PHILOSOPHY OF RIGHT 74 (Allen W. Wood ed., H.B. Nisbet trans., Cambridge Univ. Press 1991) (1820).

[233] FRIEDRICH NIETZSCHE, ECCE HOMO 12 (Anthony M. Ludovici trans. 1911) (1908) (Nietzsche characterizes his authorship as governed by a selective principle, through which experience is neither passively received nor exhaustively

The Second Circuit in *Castle Rock v. Carol Publishing Group* applied an aggregate analysis[235] and explained that when a collection of works can fairly be considered one work, like in the long-running TV series “Seinfeld,” it is sensible to regard them as one work for the purpose of establishing infringement.[236]

It is particularly appropriate for a plaintiff to rely on multiple works where the alleged infringement concerns signature-style rather than isolated compositional similarity. Signature-style is, by definition, an emergent, oeuvre-level pattern of expression that cannot be reduced to any single work but instead arises from sustained and recurrent expressive choices across many works. Generative AI systems are trained precisely on that scale: when a model ingests countless works by the same author, it does not memorize discrete compositions.[237]

---

reproduced, but actively filtered and transformed into a coherent and idiosyncratic mode of expression.); *id.* at 81 (emphasizing the physiological and lived reality of his philosophy, stating, “In this book every word has been lived, profoundly and intimately”); *id.* at 82 (“My wisdom consists in my having been many things, and in many places, in order to become one thing – in order to be able to attain one thing,” suggesting a teleological view where his various roles, including his time as a scholar, were merely “means, intervals, and accessary work” toward his ultimate life-task.).

[234] FRIEDRICH NIETZSCHE, THE BIRTH OF TRAGEDY §§ 19–21 (Wm. A. Haussmann trans., 1910) (1872) (Nietzsche’s account of tragedy as an irreducible synthesis of artistic forces anticipates an oeuvre-level conception of authorship, in which expressive identity emerges cumulatively across works rather than residing in isolated elements.).

[235] *Castle Rock Ent.*, 150 F.3d at 138 (assessing episodic television as an integrated body of expression rather than as a collection of isolated episodes).

[236] *Id.*

[237] Sag, *Copyright Safety for Generative AI*, *supra* note 126, at 295–96; *see also* Xi Chen et al., InfoGAN: Interpretable Representation Learning by Information Maximizing Generative Adversarial Nets 1–2 (June 12, 2016) (unpublished manuscript), https://arxiv.org/pdf/1606.03657 [https://perma.cc/CP38-JSX3]

Instead, GenAI distills the recurring expressive regularities that constitute the artist’s signature-style.[238]

# IV. DOCTRINAL PATHWAYS AND THEIR LIMITS

Surrogate-style is neither mere stylistic borrowing nor lawful imitation, but a form of expressive substitution operating at the level of authorial identity. This Part evaluates whether existing legal doctrines can respond to that phenomenon without destabilizing copyright’s foundational limits.

Merger; moral rights; “look and feel;” trademark and unfair competition; and plagiarism each grasp a real dimension, but none alone suffice. The parable of the “blind men and the elephant” comes to mind—each mistaking a fragment for the whole—capturing the fragmented legal responses to signature-style. This Part shows that, together, these partial insights delineate the boundaries of a coherent legal response.

## A. THE MERGER DOCTRINE INVERSED

Since *Burrow-Giles*,[239] the idea-expression dichotomy functions as a foundational organizing principle of copyright doctrine, despite persistent doubts about its conceptual coherence.[240] Expressions of ideas can be protected under

---

(referring to the disconnect between input and output as “disentangled representations”).

[238] Leon A. Gatys et al., A Neural Algorithm of Artistic Style 1 (Sept. 2, 2015) (unpublished manuscript), https://arxiv.org/pdf/1508.06576 [https://perma.cc/XTP5-P5SV] (“The system uses neural representations to separate and recombine content and style of arbitrary images, providing a neural algorithm for the creation of artistic images.”).

[239] *Burrow-Giles Lithographic*, 111 U.S. at 53.

[240] Jones argued that an idea cannot exist without its expression, and vice versa, and that the idea-expression distinction is misguided and irrelevant. Richard H. Jones, *The Myth of The Idea/Expression Dichotomy In Copyright Law*, 10 PACE L. REV. 551, 552–53 (1990) (“No ‘expressionless idea’ exists and, at least in any meaningful writing, it makes no sense to speak of an ‘expressionless idea.’”); *see also* Molly Shaffer Van Houweling, *The Freedom to Extract in Copyright Law*, 103 N.C. L. REV. 445, 447 (2025) (“Fortunately, copyright law is more subtle than the simple version of the idea/expression distinction might suggest.” Pointing to merger, scènes à faire, fair use, useful article doctrine and functionality, that “safeguard the freedom to extract.”).

copyright law, but not the ideas themselves.[241] In *Mannion v. Coors*, Judge Kaplan noted that the idea-expression dichotomy functions poorly in the visual arts.[242]

If an idea can only be expressed in one way or a few ways,[243] in other words if an idea has merged with an expression of the idea, then the combination cannot be protected.[244] The idea part of the expression weighs more heavily, in order to keep the possibility open for other authors to also express that or a similar idea.[245]

In the case of signature-style, an idea is expressed in a specific idiosyncratic way, and the combination can be identified by the public as such. The expression is more important than the concomitant idea, so that the merged combination should be protected to ensure the sustainability of current and future signature-styles. This “flipped-merger” scenario is where a style becomes so recognizable that reproducing it predictably evokes a particular author, the expressive choices constituting that style are no longer infinite. They are bounded by the very features that make the style legible. Thus, in cases of signature-style, it is the imitator—not the author—who confronts constrained expressive choice.[246]

---

[241] 17 U.S.C. § 102(b).

[242] *Mannion*, 377 F. Supp. 2d at 458 (“In the visual arts, the distinction breaks down. For one thing, it is impossible in most cases to speak of the particular ‘idea’ captured, embodied, or conveyed by a work of art because every observer will have a different interpretation.”).

[243] For example, in *Yankee Candle*, the First Circuit found that realistic photographic representation of “fruits and flowers found in nature” involved “few associated expressions, of which the most obvious was a realistic representation of the fruit or flower at issue.” Yankee Candle Co. v. Bridgewater Candle Co. 259 F.3d 25, 36 (1st Cir. 2001).

[244] Samuelson reconceptualized the doctrine to encompass ideas capable of expression in only a limited number of ways. *See* Samuelson, *Reconceptualizing Copyright’s Merger Doctrine*, *supra* note 145, at 9.

[245] *Id.* at 25 (explaining that merger preserves subsequent authors’ ability to create works based on the same idea).

[246] *See* Friedmann, *Copyright Infringement of AI-Generated Output*, *supra* note 58, at 1–2 (“In regard to signature styles, the expression weighs heavier than the idea, and that the combination of these is protectable (in contrast to the merged idea/expression, where there is only one or a few ways to express oneself, and the idea weighs heavier, so that the combination is not protectable.”).

## B. MORAL RIGHTS

The dominant deontological strands of copyright theory are personality-based[247] and dignity-based[248] accounts. The dignity-based strand of copyright theory traces back to Kant’s conception of human dignity, which grounds moral claims in respect for persons as autonomous agents rather than in instrumental social utility:

> “In the kingdom of ends everything has either a *price* or a *dignity*. What has a price can be replaced by something else as its *equivalent*, what on the other hand is raised above all price and therefore admits of no equivalent has a dignity.”[249]

The justificatory theory for copyright, and patent, in the United States is predominantly based on utilitarianism that ultimately derives back to the Intellectual Property Clause in the Constitution.[250] In contrast to Continental

---

[247] Margaret Jane Radin, *Property and Personhood*, 34 STAN. L. REV. 957, 957, 974 (1982) (“The premise underlying the personhood perspective is that to achieve proper self-development—to be a *person*—an individual needs some control over resources in the external environment.”); s*ee* HEGEL, *supra* note 232, § 66 (“Those things which constitute the will or personhood must, however, be inalienable.”).

[248] Radin, *supra* note 247, at 958 (“Welfare rights liberals find entitlement to a minimal level of resources necessary to the dignity of persons even when the entitlement must curtail the property rights of others.”); Hughes, *The Philosophy of Intellectual Property*, *supra* note 32, at 330 (“Such a justification posits that property provides a unique or especially suitable mechanism for self-actualization, for personal expression, and for dignity and recognition as an individual person.”).

[249] IMMANUEL KANT, GROUNDWORK OF THE METAPHYSICS OF MORALS 42 (Mary Gregor trans., Cambridge Univ. Press 1998) (arguing that rational beings possess dignity insofar as they are capable of autonomous self-legislation and must therefore be treated always as ends in themselves).

[250] The utilitarian theory of intellectual property (copyright and patent) is anchored in the copyright and patent clause. U.S. CONST. art. I, § 8, cl. 8 (“The Intellectual Property Clause of the Constitution grants Congress the power ‘[t]o promote the Progress of Science and useful Arts, by securing for limited Times to Authors and Inventors the exclusive Right to their respective Writings and Discoveries.’”); *see also* Hughes, *The Personality Interest of Artists and Inventors*, *supra* note 60, at 81 (“Judges and commentators considering intellectual property have historically been true to this formula; copyrights

Europe, neither the personality nor the dignity-based theories of copyright have been able to doctrinally take root in the United States.[251] There is an interest in protecting outputs not selves.[252]

However, the personality theory of copyright has been used as a powerful rhetorical device with an intuitive appeal.[253] The Office’s guidance makes clear that AI assisted works could be protected under copyright if there is sufficient human authorship.[254] Contemporary AI authorship cases such as *Thaler v. Perlmutter*,[255] revealed that United States copyright law denies personality theory at the level of justification while quietly depending on it. Dr. Stephen Thaler was not able to register the AI generated image named “A Recent Entrance to Paradise,” since there was allegedly no human intervention.[256] This implies that a link between a

---

and patents are viewed as an ex ante incentive structure to produce the most social wealth at the least cost.”).

[251] Roberta Rosenthal Kwall, *Copyright and the Moral Right: Is an American Marriage Possible?*, 38 VAND. L. REV. 1, 5–16 (1985).

[252] *See* Amy M. Adler, *Against Moral Rights*, 97 CALIF. L. REV. 263, 271 (2009) (“freeing art from the control of the artist”).

[253] Hughes, *The Philosophy of Intellectual Property*, *supra* note 32, at 330 (“Like the labor theory, the personality theory has an intuitive appeal when applied to intellectual property: an idea belongs to its creator because the idea is a manifestation of the creator's personality or self.”).

[254] *See* Copyright Registration Guidance: Works Containing Material Generated by Artificial Intelligence, 88 Fed. Reg. at 16192.

[255] *Thaler II*, 130 F.4th at 1041.

[256] The U.S. Copyright Office rejected the registration of “A Recent Entrance to Paradise.” Letter from U.S. Copyright Rev. Bd. to Ryan Abbott, Esq., Re: Second Request for Reconsideration for Refusal to Register a Recent Entrance to Paradise (Correspondence ID 1-3ZPC6C3; SR # 1-7100387071) (Feb. 14, 2022), at 1 [hereinafter Letter to Ryan Abbott]; *Thaler I*, 687 F. Supp. 3d at 146 and *Thaler II*, 130 F.4th at 1051 affirmed that copyright protection is limited to works of human authorship, in other words: that there needs to be a link between human author and work; *see also* Jane C. Ginsburg, *Humanist Copyright*, 6 J. FREE SPEECH L. 91, 92 (2025) (“[A]n AI system will not be a ‘work of authorship’ unless human participation has determinatively caused the creation of the output.”); *id.* at 148–49 (This causal link requires the human author to be the ‘proximate and determinative cause’ of the output, rather than just a ‘but-for’ cause like someone who merely provides a simple prompt.); *but see* Ryan E. Gooding, *Recognizing Partial AI Authorship: Toward a More Permissive Copyright Regime*, WIS. L. REV. 1333, 1360 (2024) (criticizing the U.S. Copyright Office’s guidance for excluding AI-generated content and

human author and a work is imperative for copyright eligibility.[257] Thaler petitioned for a writ of certiorari at the Supreme Court in October 2025.[258] The Department of Justice (DOJ) has filed a brief opposing the writ of certiorari.[259]

---

notes that the Constitution and the Copyright Act do not expressly mandate human authorship and that the current rule conflates derivative and compilation doctrines); *see also* Robert C. Denicola, *Ex Machina: Copyright Protection for Computer-Generated Works*, 69 RUTGERS UNIV. L. REV. 251, 286 (2016) (calling the distinction between creation and generation unnecessary, and contends that works produced by algorithms are “indistinguishable in substance and value” from human works).

[257] *See* Shlomit Yanisky-Ravid & Luis Antonio Velez-Hernandez, *Copyrightability of Artworks Produced by Creative Robots and Originality: The Formality-Objective Model*, 19 MINN. J.L. SCI. & TECH. 1, 2, 36 (2018) (the authors argue that creative robots as autonomous entities are capable of holding copyrights in artworks they produce, but that originality is a hurdle and should be reinterpreted using a formal, objective and descriptive approach.); *id.* at 12-14 (arguing that robots possess features, such as being autonomous, independent, and unpredictable that make them eligible for authorship); *but see* Ryan Abbott & Elizabeth Rothman, *Disrupting Creativity: Copyright Law in the Age of Generative Artificial Intelligence*, 75 FLA. L. REV. 1141, 1183 (2023) (Failing to provide protection of AI-generated content is a “socially wasteful outcome” because it forces producers to employ human authors even when “an AI could complete a task better, faster, and cheaper,” and certain socially valuable AI-generated works “will never be created or disseminated.”).

[258] Petition for Writ of Certiorari, *Thaler, supra* note 138, at 34 (petition filed seeking review of the D.C. Circuit’s March 18, 2025 decision affirming the denial of copyright registration for a work listed as authored by an artificial intelligence system on the ground that the Copyright Act requires human authorship); *see also* Brief of Amici Curiae in Support of Petitioner, *Thaler*, No. 25-449 (U.S. Oct. 31, 2025) (supported by 14 law professors, researchers, and attorneys, including: Shlomit Yanisky-Ravid, Lawrence Lessig, and the Penn State Dickinson Law School IP Clinic).

[259] The DOJ’s opposition brief argues that the Act’s text, structure, and precedent confirm that “author” means a human, citing provisions on vesting, term measured by human life, heirs, signatures, domicile/nationality, and joint works requiring intention, all inapplicable to machines. The brief invokes several authorities to underscore that copyright protects works reflecting human intellectual conception, distinguishing “merely mechanical” processes. *See* Brief for the Respondents in Opposition at 2–5, *Thaler*, No. 25-449 (U.S. Jan. 23, 2026).

*Burrow-Giles* presupposed human authorial personality behind the work without naming it,[260] whereas *Thaler* confronts the absence of such a personality directly.[261] It denies protection precisely because no human expressive will can be located behind the output.[262] Ginsburg,[263] and also this Author endorse the necessity to link humans to works as a prerequisite for copyright eligibility.[264]

Generative AI systems produce images that are stylistically legible, evoke a recognizable authorial manner but are detached from any originating personality.[265] This is the inversion of personality theory: expression without a self, style without authorship and recognition without responsibility. The harm that is caused is not merely economic—it is ontological. The market treats surrogate-style as interchangeable with signature-style, while the law insists that no personality interest exists to be harmed.[266]

---

[260] *Burrow-Giles Lithographic*, 111 U.S. at 58 (“By writings in that clause is meant the literary productions of those authors, and Congress very properly has declared these to include all forms of writing, printing, engravings, etchings, etc., by which the ideas in the mind of the author are given visible expression.”)*; see also* Naruto v. Slater, 888 F.3d 418, 426 (9th Cir. 2018) (affirming that the Office and the Court are only willing to see human-animals as authors); *see also* Urantia Found. v. Maaherra, 114 F.3d 955, 957–59 (9th Cir. 1997) (the Ninth Circuit held that a book containing words “‘authored’ by non-human spiritual beings” can only gain copyright protection if there is “human selection and arrangement of the revelations”); *see also* Ginsburg, *supra* note 256, at 134.

[261] *Thaler II*, 130 F.4th at 1043 (Dr. Thaler confirmed the image was autonomously generated via AI and lacks traditional human authorship, arguing that a human authorship requirement is “unconstitutional and unsupported by either statute or case law.”).

[262] *Thaler I*, 687 F. Supp. 3d at 146, affirmed by *Thaler II*, 130 F.4th at 1039 (confirming that copyright protection is limited to works of human authorship).

[263] Ginsburg, *supra* note 256, at 111 (“In the Holmesian justification for copyright, exclusive rights vest in authors because their personalities invest their works.”).

[264] *See* Friedmann, *Copyright as Affirmative Action*, *supra* note 57, at 1–2; *see also* Friedmann, *Creation and Generation Copyright Standards*, *supra* note 39, at 118; *see also Bleistein*, 188 U.S. at 250.

[265] Melissa Heikkilä, *This Artist Is Dominating AI-generated Art. And He’s Not Happy About It*, MIT TECH. REV. (Sept. 16, 2022), https://www.technologyreview.com/2022/09/16/1059598/this-artist-is-dominating-ai-generated-art-and-hes-not-happy-about-it/ [https://perma.cc/GE2P-3KMA] (Rutkowski’s signature-style for fantasy topics); Hoel, *Welcome to the Semantic Apocalypse*, *supra* note 117 (“Ghiblification,” AI-generated surrogate-style of Studio Ghili’s signature-style).

The Berne Convention for the Protection of Literary and Artistic Works requires members of the Berne Union to provide, at a minimum, rights of attribution and integrity.[267] Since 1989, the United States is a party to the Berne Convention[268] and has to incorporate at least these moral rights into its copyright regime.[269] It has hardly explicitly implemented any moral rights, with the notable exception of the Visual Artists Rights Act (VARA).[270] Rather than adopting a comprehensive moral rights framework, the Copyright Office has taken the position that the United States satisfies its Berne Convention obligations through a patchwork of existing doctrines that function as substitutes for formal moral rights.[271]

The United States’s moral rights provisions under VARA are narrow in scope and limited. Only certain visual artists have the rights of attribution, to be credited as author of their work and only to prevent false attribution,[272] and integrity, to prevent intentional distortion, mutilation, or modification of their work that would harm their honor or reputation, for works of visual art.[273] These rights are limited to a small category of works, paintings, drawings, prints, sculptures, or still photographs produced in limited editions of 200 or fewer copies, signed and numbered.[274] Many types of art, like most digital illustrations, cartoons, or any works made for hire,[275] fall outside VARA’s scope.[276] Beside the limited scope, VARA’s moral rights are waivable,[277] and courts have interpreted it restrictively.[278]

---

[266] Heikkilä, *supra* note 265*;*. Hoel, *Studio Ghibli Style, supra* note 26.

[267] Berne Convention for the Protection of Literary and Artistic Works art. 6*bis*, Sep. 9, 1886–Sep. 28, 1979, S. Treaty Doc. No. 99-27.

[268] Berne Convention Implementation Act of 1988, Pub. L. 100-568, 102 Stat. 2853 (Oct. 31, 1988).

[269] Art. 6*bis*(1) Berne Convention obliges Berne Union members to protect the moral rights of attribution and integrity, respectively. Berne Convention for the Protection of Literary and Artistic Works, *supra* note 267, art. 6*bis*.

[270] 17 U.S.C. §§ 106A(a)(1), (2); *see also* Note, *Visual Artists’ Rights in a Digital Age*, 107 HARV. L. REV. 1977, 1985 (1994).

[271] *See* U.S. COPYRIGHT OFF., AUTHORS, ATTRIBUTION, AND INTEGRITY: EXAMINING MORAL RIGHTS IN THE UNITED STATES 5 (2019), https://www.copyright.gov/policy/moralrights/full-report.pdf [https://perma.cc/62UC-KJSZ] [hereinafter AUTHORS, ATTRIBUTION, AND INTEGRITY]; *see, e.g.*, Georg H. C. Bodenhausen, *United States Copyright Protection and the Berne Convention*, 13 BULL. COPYRIGHT SOC’Y U.S.A. 215, 221 (1966); Ralph S. Brown, *Adherence to the Berne Copyright Convention: The Moral Rights Issue*, 35 J. COPYRIGHT SOC’Y OF THE U.S.A. 196, 204 (1988); Justin Hughes, *American Moral Rights and Fixing the Dastar “Gap,”* 2007 UTAH L. REV. 659, 664–77 (2007) [hereinafter Hughes, *American Moral Rights*].

[272] 17 U.S.C. § 106A(a)(1)(B).

VARA does allow an artist to prevent use of their name on works they did not create.[279] If, for instance, someone took an AI generated painting in artist X’s style and explicitly put X’s signature or name on it, X would have a VARA claim to bar that false attribution.[280] But if the copier is not overtly attributing the work to artist X – she is just selling it as “AI generated art” or under her own name – VARA does not provide a right to force attribution or to stop the stylistic copying. The mischief here is implied or public attribution confusion, not a direct false naming by the infringer.

---

[273] *Id.* § 106A(a)(3)(A).

[274] *Id.* § 101 (“work of visual art”).

[275] Carter v. Helmsley-Spear, Inc., 861 F. Supp. 303, 322 (S.D.N.Y. 1994), *rev’d*, 71 F.3d 77 (2d Cir. 1995); Carter v. Helmsley-Spear, Inc., 71 F.3d 77, 85, 87–88 (2d 1995) (The Second Circuit reversed the District Court on the ground that the installation constituted a work made for hire and thus fell outside VARA’s scope; the Supreme Court subsequently denied certiorari, leaving the Second Circuit’s restrictive interpretation of VARA undisturbed.).

[276] 17 U.S.C. § 101.

[277] *See id.* § 106A(e) (the moral rights of attribution and integrity cannot be transferred but may be waived).

[278] Phillips v. Pembroke Real Est., Inc., 459 F.3d 128, 129 (1st Cir. 2006) (The First Circuit wrote: “we hold that VARA does not apply to site-specific art at all,” allowing removal of sculptural installations from a public park, limiting the integrity right of VARA.); Mass. Museum of Contemp. Art Found., Inc. v. Büchel, 593 F.3d 38, 47–48 (1st Cir. 2010) (The First Circuit Affirmed the District Court’s ruling that because there was “no enforceable written or oral contract defining the parties’ relationship,” the artist’s ability to dictate the use of the materials he left behind was severely limited under the [VARA] statutes.); Kelley v. Chi. Park Dist., 635 F.3d 290, 300 (7th Cir. 2011) (A living garden installation was not a protectable “work of visual art” under VARA because it was not fixed and was inherently changeable due to natural growth. Therefore, the park district’s alteration and removal of the garden did not violate VARA moral rights.).

[279] *See* 17 U.S.C. § 106A(a)(1)(B).

[280] *See id.*

Moreover, VARA’s integrity right, preventing prejudicial modifications, typically covers acts like defacing a painting or displaying it in a mutilated form.[281] An AI generated lookalike is not a modification of artist X’s actual work, so it falls outside this protection. A violation of the right of integrity would arise only if an AI system or user altered artist X’s actual painting—for example, by changing colors or adding elements—in a manner prejudicial to her honor or reputation.[282]

The legislative history shows Congress was unwilling to extend broad attribution rights or any generalized protection for an artist’s “honor” beyond concrete alterations to their works.[283]

Thus, VARA and United States moral rights in general provide little solace to artists whose signature-style is copied. VARA was drafted between 1987 and 1990 with physical artworks and specific instances of distortion in mind, not the generation of an existent artist’s style, and one can argue that the evaluation of VARA in 2017[284] was just a little too early for that as well. As pointed out above, an important paper was published that year that made generative AI possible.[285]

Unless Congress will expand VARA or will enact a new right, for example, a right against style-misattribution, artists must rely on other theories. At first sight, moral rights doctrines, particularly attribution and integrity, appear well suited to address surrogate-style. If an artist’s identity is bound up with a recognizable expressive manner, unauthorized simulation may distort that identity or mislead audiences. However, moral rights usually address works, not elements of works over the course of time.

---

[281] *See id.* § 106A(a)(3)(A).

[282] *See id*.

[283] *See* Study on the Moral Rights of Attribution and Integrity, 82 Fed. Reg. 7870, 7871 (Jan. 23, 2017) (“The majority of those who testified before Congress argued against any change to U.S. law concerning an artist’s right to control attribution or any alteration to his creation, stating that current U.S. law was sufficient.”); David E. Shipley, *The Empty Promise of VARA: The Restrictive Application of a Narrow Statute*, 83 MISS. L.J. 985, 986–90 (2014) (describing VARA as narrow and insufficient relative to broader moral-rights protections); *see also* Timothy M. Casey, *The Visual Artists Rights Act*, 14 HASTINGS COMM. & ENT. L.J. 85, 88 (1991).

[284] *See* Study on the Moral Rights of Attribution and Integrity, 82 Fed. Reg. at 7874.

[285] *See* Vaswani et al., *supra* note 149, at 1.

The duration of VARA’s right of attribution and integrity is limited for the life of the author.[286] The link between author and work is after all the underlying reason to confer moral rights. To extend a moral right to the family of the author would not make sense from a meritocratic perspective.[287] Therefore, any protection for a signature-style should be limited to the period when the artist is alive.

In the absence of an effective moral rights solution in case of surrogate-style, the state right of publicity might provide solace. In *Andersen*, the plaintiffs alleged that the defendants violated their rights “in their artistic identities,” because the AI allowed users to prompt “in the style of” their artistic identities.[288] The plaintiffs link their “artistic identities” which could be protected by the right of publicity,[289] to their styles.[290] Their names have indeed been used to invoke their style. Both the right of publicity and the personality theory of copyright rest on the premise that creative expression extends the human person rather than functioning solely as an economic commodity.[291]

## C. “Look and Feel” Analysis

In 1970, in *Roth Greeting Cards v. United Card Co.*, the Ninth Circuit recognized infringement based on the overall aesthetic combination of elements, even though the individual components, short phrases, simple drawings, layout conventions, were themselves unprotectable.[292]

[286] 17 U.S.C. § 106A(d)(1).

[287] *See* Danny Friedmann, *Meritocracy of Intellectual Property Within the Bandwidth of Equality: Calibrating the Engine of Creativity, Commerce and Innovation*, 38 Int’l J. for the Semiotics of L. 1433, 1438 (2025).

[288] *Andersen*, 700 F. Supp. 3d at 872.

[289] Cal. Civ. Code § 3344. *See* White v. Samsung Elecs. Am., Inc., 971 F.2d 1395, 1398–99 (9th Cir. 1992) (recognizing that California’s common law right of publicity protects identity itself and is not confined to literal appropriation of a person’s name or likeness); *see also* Waits v. Frito-Lay, Inc., 978 F.2d 1093, 1098–99 (9th Cir. 1992) (holding that a distinctive attribute may be protected when it sufficiently identifies the plaintiff and is commercially exploited without consent).

[290] *Andersen*, 700 F. Supp. 3d at 872 (“In support of their common law claim, they allege that defendants are violating their rights in their ‘artistic identities’ - not just their rights in their works - because the products allow users to request Output Images ‘in the style’ of their artistic identities.”).

[291] Radin, *supra* note 247, at 957–58 (1982) (protecting creative works as extensions of personality enables “proper self-development” by safeguarding the author’s dignity, autonomy, and public recognition).

The Court held that copyright can be infringed when a defendant copies the “total concept and feel”[293] of a work—the selection, coordination, and arrangement of otherwise banal elements—thereby shifting analysis from atomistic comparison to holistic visual impression. This makes also non-literal infringement possible.[294]

Judge Kilkenny’s dissent in *Roth Greeting Cards* warned against finding infringement based on the “overall arrangement” when the allegedly copied elements are individually uncopyrightable ideas, phrases, or commonplace design features.[295]

In 2015, in *DC Comics v. Towle*, the Ninth Circuit held that the Batmobile, as depicted across films, television, and comics, constitutes a copyrightable character because it displays consistent, distinctive expressive traits that are recognizable whenever it appears, despite variations in specific design details.[296] No single feature (bat-motif, sleek body, weaponry, jet engine, dark color) is decisive, instead, recognizability arises from their integrated configuration.[297]

*Apple v. Microsoft*[298] and *Lotus v. Borland*[299] delineate the outer boundary of copyright protection for software “look and feel,” and reflect a broader doctrinal reluctance to recognize Gestalt-based expression where holistic similarity is attributable to functional constraint.[300] In *Apple*, the Ninth Circuit confined protection for graphical user interfaces through analytic dissection that excluded elements dictated by efficiency, external standards, or prior licensing, thereby narrowing the domain of protectable expression notwithstanding the interface’s integrated visual impression.[301] *Lotus* extended this logic, holding that a menu command hierarchy—the structural source of the program’s overall user experience—constitutes an uncopyrightable method of operation under § 102(b), such that Gestalt-level similarity carries no independent legal significance.[302] Together, the decisions establish that the experiential unity of a work cannot ground copyright protection when it emerges from functional or standardized determinants. This limitation now frames contemporary debates over the permissibility of AI systems replicating an artist’s recognizable stylistic configuration.

---

[292] Roth Greeting Cards v. United Card Co., 429 F.2d 1106, 1109 (9th Cir. 1970).

[293] *Id.* at 1110 (“We conclude that each of Roth’s cards, considered as a whole, represents a tangible expression of an idea and that such expression was, in totality, created by Roth.”).

[294] *See* Peter Pan Fabrics, Inc. v. Martin Weiner Corp., 274 F.2d 487, 489 (2d Cir. 1960).

[295] *Roth Greeting Cards*, 429 F.2d at 1111 (Kilkenny, J., dissenting).

[296] *DC Comics*, 802 F.3d at 1015 (“The Batmobile has varied in appearance over the years, but its name and key characteristics as Batman's personal crime-fighting vehicle have remained consistent.”).

[297] *Id.* at 1021.

[298] *See* Apple Comput., Inc. v. Microsoft Corp., 35 F.3d 1435, 1438 (9th Cir. 1994)

[299] *See* Lotus Dev. Corp. v. Borland Int’l, Inc., 516 U.S. 233, 233 (1996), *aff’g* 49 F.3d 807, 809 (1st Cir. 1995).

[300] *See Apple Comput.*, 35 F.3d at 1439.

One can argue that *Comput. Assocs. Int’l, Inc. v. Altai, Inc.*, which introduced the abstraction-filtration-comparison test,[303] structurally displaced holistic similarity and made “look and feel” claims largely untenable in software copyright. Judges seem to prefer to break things down into elements and filter out those dictated by ideas or functionality or common to the genre (scènes à faire).[304] The holistic “total impression” inquiry has gained broader judicial acceptance than the once-expansive look-and-feel doctrine, not as its diluted successor but as a constrained comparison that—typically following abstraction and filtration—assesses similarity only with respect to protectable expressive elements.[305]

## D. TRADEMARK

Midjourney’s CEO posted a list of 4,700 artists on Discord, the platform that hosts Midjourney, to promote that the image-generating AI could generate in the various styles of the listed artists.[306] Judge Orrick denied Midjourney’s motion to dismiss the Lanham Act claims, and held that “[w]hether or not a reasonably prudent consumer would be confused or misled by the Names List and showcase to conclude that the included artists were endorsing the Midjourney product can be tested at summary judgment.”[307]

---

[301] *Id*. at 1142–45.

[302] *Lotus Dev. Corp.*, 516 U.S. at 815–18.

[303] Comput. Assocs. Int’l, Inc. v. Altai, Inc., 982 F.2d 693, 706–07 (2d Cir. 1992).

[304] *See id*. at 709–10.

[305] *See Apple Comput.*, 35 F.3d at 1443–46 (explicitly rejects broad GUI “look and feel” claims, requiring filtering out licensed, functional, and standard elements).

[306] *See* Andersen v. Stability AI Ltd., 744 F. Supp. 3d 956, 981 (N.D. Cal. 2024).

Trademark law addresses confusion as to source, sponsorship, or affiliation.[308] It can also protect famous trademarks against dilution by blurring and tarnishment.[309] Where a signature-style functions as a source identifier,[310] its unauthorized simulation may mislead consumers even absent explicit branding.[311]

An artist’s name or brand can certainly function as a trademark.[312] But an artist’s signature-style is not a traditional trademark; it is not “any word, name, symbol, or device, or any combination thereof,”[313] or trade dress[314] easily defined.

Nonetheless, one could argue that a signature-style is distinctive and could serve as a source-identifier in the art market. Consumers see a painting with certain hallmarks and recognize it as Artist X’s work. In that sense, an artist’s signature-style might be analogized to trade dress, the distinctive “packaging” of a product that, when consistently used, tells consumers of its origin.[315]

---

[307] *Id*. at 978.

[308] 15 U.S.C. § 1125(a).

[309] *Id.* § 1125(c)(2)(B) and (C); *see also* Danny Friedmann, *Trademark Dilution by Blurring, Tarnishment and Free Riding, and Honest Practices in Industrial or Commercial Matters, in* ELGAR ENCYCLOPEDIA OF INTELLECTUAL PROPERTY LAW 1 (Paul Torremans et al. ed., Edward Elgar Publishing, 2026).

[310] 15 U.S.C. § 1127 (a trademark is a term “to identify and distinguish his or her goods, including a unique product, from those manufactured or sold by others and to indicate the source of the goods, even if that source is unknown.”).

[311] WILLIAM M. LANDES & RICHARD A. POSNER, THE ECONOMIC STRUCTURE OF INTELLECTUAL PROPERTY LAW 259 (2003) (“Given that the market distinguishes sharply between a Stella and a look-alike, or a Warhol and a look-alike, the analysis of trademark law . . . implies that confusingly similar copies of original works, unless they carry a clear disclaimer of authenticity, violate the original artist’s trademark in his instantly recognizable style.”).

[312] Under the Lanham Act, a mark that is “primarily merely a surname” (15 U.S.C. § 1052(e)(4)) or a name that identifies a particular living individual (15 U.S.C. § 1052(c)) needs to first acquire secondary meaning so that it can be registered at the Principal Register. If the artist’s name is “suggestive,” “arbitrary,” or “fanciful,” it is inherently distinctive and can directly be registered at the Principal Register. *See also* Abercrombie & Fitch Co. v. Hunting World, Inc., 537 F.2d 4, 10 (2d Cir. 1976).

[313] 15 U.S.C. § 1127.

[314] *Id.* § 1125(a)(3).

One could argue that artistic style is “functional” in the sense of being the method to achieve an aesthetic outcome, though not functional in a utilitarian sense.[316]

Even if one sets aside style as the trademark and instead focuses on the artist’s name or persona, trademark law (specifically false designation of origin under the Lanham Act, § 43(a)[317] might come into play if an AI company or user does something that confuses consumers about the origin of artwork. For instance, if an AI platform advertises “Now you can create paintings in the style of Artist X!” or calls a filter “the Ghibli-filter,” they are using the artist’s name or brand in commerce. This could possibly be actionable as implying endorsement or sponsorship by the artist or studio. A registered trademark is not required.[318]

However, *Dastar v. Twentieth Century Fox* is the biggest hurdle to protect signature-style with trademark law.[319] In *Dastar*, the Supreme Court confronted a claim of “reverse passing off” where Dastar copied footage from Fox’s TV series, repackaged it, and sold it as its own without credit to Fox or the original creator.[320] Fox argued this was a false designation of origin, that the origin of the content was being misrepresented.[321] Justice Scalia, writing for the Court, held that the phrase “origin of goods” in § 43(a) refers to the producer of the tangible goods sold; the physical videotapes, not the creator of the underlying content.[322] The failure to credit the original television series thus did not give rise to Lanham Act liability, but instead reflected a copyright claim, precluded by the work’s entry into the public domain, thinly veiled as a trademark action.[323] The Court explicitly warned that allowing Lanham Act claims in such scenarios would create a “species of mutant copyright law” giving authors perpetual rights by requiring attribution even after copyright expires.[324] *Dastar* thus prevents using trademark law to get a de facto attribution right or to stop copying of content just because it is uncredited.

---

[315] *See id.* § 1125(a).

[316] Qualitex Co. v. Jacobson Prods. Co., 514 U.S. 159, 170 (1995) (“The ‘ultimate test of aesthetic functionality,’ it explains, ‘is whether the recognition of trademark rights would significantly hinder competition.’”).

[317] 15 U.S.C. § 1125(a).

[318] *Id.*

[319] Dastar Corp. v. Twentieth Century Fox Film Corp., 539 U.S. 23, 27–28 (2003).

[320] *Id.* at 27–28.

[321] *Id.* at 24, 31–33, 36.

[322] *Id.* at 32–34.

[323] *See id.* at 34 (describing the respondents’ attempt to use the Lanham Act to achieve what copyright law no longer allowed); *id.* at 38 (“no Lanham Act liability attaches to Dastar.”).

Also, First Amendment considerations, like the *Rogers v. Grimaldi* test, may permit use of names in an expressive context if not explicitly misleading, though that mainly applies to titles of artistic works.[325]

At first glance, protection against trademark dilution might be a better fit for signature-style.[326] If an artist’s name or a very famous style is considered a famous mark, unauthorized use even without confusion could tarnish or dilute its distinctiveness. But in practice, style alone is not recognized as a “mark,” and dilution law is usually for very well-known brand identifiers, the name “Disney” or the Mickey Mouse silhouette as a mark.[327]

Thus, trademark law provides only a narrow and indirect tool for protecting signature style. Even so, trademark doctrine offers two instructive principles. It treats consumer perception as legally salient, and it recognizes that identity may be conveyed through non-verbal cues.[328] Both insights align with the realities of surrogate-style.

---

[324] *Id*. at 34.

[325] Rogers v. Grimaldi, 875 F.2d 994, 1006 (2d Cir. 1989) (“First, titles which are artistically relevant to an underlying work but are ‘explicitly misleading’ violate the Lanham Act. Second, titles which are artistically relevant but ‘ambiguous or only implicitly misleading’ do not violate the Lanham Act.”).

[326] 15 U.S.C. § 1125(c)(2)(B) (protection against trademark dilution by blurring); *id.* § 1125(c)(2)(C) (protection against trademark dilution by tarnishment).

[327] *Id.* § 1125(c)(1) (Protection against dilution is only for owners of famous marks.).

[328] These trademarks that communicate to the consumer via non-verbal cues include three-dimensional trademarks and scent marks. *See* Danny Friedmann, *The Bottle is the Message: Only the Distinctive Survive as 3-D Community Mark*, 63 GRUR INT 1195, 1207 (2014); *see also* Danny Friedmann, *EU Opens Door for Sound Marks: Will Scent Marks Follow*, 10 J. INTELL. PROP. L. & PRAC. 931 (2015).

## E. UNFAIR COMPETITION

Mimetic rivalry[329] presupposes reciprocity,[330] reputational risk,[331] and thus, the possibility of failure. Large-scale stylistic imitation, especially when mediated by generative systems, breaks this symmetry by extracting value without entering the competitive process that produced it. Doctrinally, surrogate-style is best understood not as confusion of authorship, but as misappropriation of expressive goodwill: a form of free-riding on a socially recognized artistic identity that was built up over a long period. On this account, copyright and unfair-competition law converge on a common concern: not whether signature-style is protectable in the abstract, but whether its systematic replication functions as an unfair substitute for the author’s presence in the market.

Although trademark infringement is a core form of unfair competition, the Lanham Act—while centered on trademark protection—reaches broader forms of unfair competition beyond traditional infringement. Beside trademark infringement, unfair competition encompasses other business torts, false advertising, and trade secret theft.[332] Passing off is misrepresenting one’s goods as another’s,[333] which would be the case if someone tries to sell surrogate-style pretending it is signature-style. At the federal level, unfair competition claims in the IP sense usually fall under the Lanham Act[334] or the Federal Trade Commission (FTC) Act, which prohibits deceptive trade practices.[335]

---

[329] DECEIT, DESIRE, AND THE NOVEL, *supra* note 10, at 7 (“A *vaniteux* will desire any object so long as he is convinced that it is already desired by another person whom he admires. The mediator here is a *rival*, brought into existence as a rival by vanity, and that same vanity demands his defeat.”); *see also* GIRARD, MIMESIS, *supra* note 61, at 242 (“Economic life is an example of an internal mediation that produces an enormous, even a frightening amount of innovation, since it ritualizes and institutionalizes mimetic rivalry, the rules of which are willingly obeyed.”).

[330] GIRARD, MIMESIS, *supra* note 61, at 168 (in the development of double mediation, “the reciprocity of the model and the disciple is now complete.”).

[331] *Id.* at 18 (identifies reputation as one of the abstract values of vanity—alongside nobility, money, and power—that only “seem to be concrete” but are actually illusory projections of desire).

[332] *Unfair Competition*, CORNELL L. SCH.: LEGAL INFO. INST. (June 2025), https://www.law.cornell.edu/wex/unfair_competition [https://perma.cc/8D3A-7SSQ].

[333] 15 U.S.C. § 1125(a).

The FTC Act’s § 5 could theoretically be invoked if an AI service provider engaged in “unfair or deceptive acts,”[336] but that is typically used for consumer protection,[337] for example, false claims about AI,[338] or data use,[339] rather than protecting a competitor’s interests like an artist’s signature-style. The FTC likely would not step in unless there was widespread consumer deception or harm to market competition in a broader sense.

At the state level, unfair competition laws, often echoing the Lanham Act, and common law torts may offer some flexibility. One key doctrine is the common law misappropriation tort stemming from *International News Service* ("INS") *v. Associated Press* ("AP").[340] In 1918, applying federal common law in the pre-*Erie* era,[341] the Supreme Court recognized a quasi-property interest in news gathered by one competitor, enforceable against a rival’s free riding.[342] The essence was that INS was copying AP’s time-sensitive news and selling it as its own, which the Court found to be unfair competition, even though news facts are not copyrightable.[343] This misappropriation doctrine was subsequently adopted in some form, in certain states,[344] as a state law tort, often called “hot news” misappropriation.[345] Its elements typically include: the plaintiff generated information or material at some cost or labor; the material is time-sensitive; the defendant free rides on it; the defendant is in direct competition; and the free riding reduces the incentive to produce the material.[346]

---

[334] *See* GENERATIVE AI TRAINING, *supra* note 32, at 31; *see Dastar*, 539 U.S. at 28–29 (explaining that § 43(a) supplies a federal remedy for specified unfair trade practices, including false designation of origin and misleading representations); 15 U.S.C. § 1125(a)(1).

[335] 15 U.S.C. §§ 41–58.

[336] Section 5 of the Federal Trade Commission Act declares “unfair methods of competition in or affecting commerce” to be unlawful. *Id.* § 45(a)(1); Statement of Enforcement Principles Regarding “Unfair Methods of Competition” Under Section 5 of the Federal Trade Commission Act, 80 Fed. Reg. 57056, 57056 (Sept. 21, 2025) [hereinafter Statement of Enforcement Principles].

[337] *See* Statement of Enforcement Principles, 80 Fed. Reg. at 57056 (“The Commission will be guided by the public policy underlying the antitrust laws, namely, the promotion of consumer welfare.”).

[338] Complaint ¶ 1, *In re* DoNotPay, Inc., No. C-4812 (F.T.C. Jan. 14, 2025) (DoNotPay claimed to offer an AI-service that was “the world’s first robot lawyer,” however the product did not fulfill its ambitious representations that the service could serve as a substitute for the expertise of a human attorney.).

[339] *See* Complaint ¶ 13, *In re* Facebook, Inc., No. C-4365 (F.T.C. Aug. 10, 2012) (FTC asserted that Facebook breached its privacy commitments to consumers and later failed to comply with a 2012 Commission order.).

[340] Int’l News Serv. v. Associated Press, 248 U.S. 215, 242 (1918).

[341] Erie R.R. Co. v. Tompkins, 304 U.S. 64, 78 (1938) (“There is no federal general common law.”).

One could argue that generative AI service providers are in competition with artists for providing art to consumers, and that they are free-riding on artists’ years of labor that created their signature-styles. This is conceptually similar to taking AP’s news, which AP gathered at great expense, and selling it by simply rewriting it.[347] The artist’s signature-style was “costly” to develop.[348] So without prior authorization, the AI service provider appropriates copyrighted works, trains on the signature styles extracted from them, and deploys surrogate-style outputs that compete directly with the originating artists. Framed as the misappropriation of the labor, skill, and goodwill embodied in an artist’s cultivated reputation and distinctive style, the claim may supply an extra element beyond exclusive rights in specific works. That extra element might be the element of competition and free riding, which pure copyright infringement does not require.

---

[342] *Int’l News Serv.*, 248 U.S. at 236.

[343] *Feist Publ’ns*, 499 U.S. at 344–45 (“The most fundamental axiom of copyright law is that ‘[n]o author may copyright his ideas or the facts he narrates.’” (quoting Harper & Row, Publishers, Inc. v. Nation Enterprises, 471 U.S. 539, 556 (1985))).

[344] Katherine F. Horvath, *NBA v. Motorola: A Case for Federal Preemption of Misappropriation?*, 73 NOTRE DAME L. REV. 461, 467 (1998) (“Twenty years after INS, misappropriation had been adopted as the law in Pennsylvania, Texas, New York and Missouri, and misappropriation gradually extended to more states.”).

[345] *See* Julya E. Vekstein, *A Hot Mess: How Hot-News Misappropriation Bypassed Copyright Law in Barclays v. TheFlyontheWall.com and Gave Originators a Propriety Right in Facts*, 61 CATH. U. L. REV. 297 (2012).

[346] Horvath, *supra* note 344, at 464; *see also* Nat’l Basketball Ass’n v. Motorola, Inc., 105 F.3d 841, 845 (2d Cir. 1997) (the Second Circuit, applying limited hot-news misappropriation to cases where plaintiff generates time-sensitive information at cost; defendant free-rides on that effort; the parties are in direct competition; free-riding threatens the plaintiff’s economic incentive to produce the information).

[347] *Int’l News Serv.*, 248 U.S. at 231 (the defendant INS obtained AP news through bribing newspaper employees for advance access, inducing AP members to breach bylaws, and copying or rewriting news from bulletins and early editions for resale).

[348] *See supra* Part II.A.

However, the federal copyright statute preempts state law claims that are equivalent to copyright and involve works of authorship fixed in a tangible medium.[349]

Some states have broad unfair competition statutes, like the California Unfair Competition Law, that outlaws “any unlawful, unfair or fraudulent business act or practice and unfair, deceptive, untrue or misleading advertising.”[350] One could attempt to characterize surrogate-style as “unfair” even if not unlawful – basically an equitable argument. California courts, however, often tether “unfair” to some policy or legislatively declared norm.[351] A law stating that surrogate-style generation is wrongful would be helpful.

## F. PLAGIARISM

Alfred Hitchcock said that “self-plagiarism is style.”[352] An artist’s personal style often consists of repeating oneself, reusing themes, motifs, and techniques such that over time, an author’s works bear their unmistakable stamp. However, artists are expected to develop their own consistent style but not self-plagiarize. Signature-style is an emergent property of an oeuvre, not a discrete copied element.

---

[349] 17 U.S.C. § 301.

[350] CAL. BUS. & PROF. CODE § 17200 (West 2021).

[351] *See* Cel-Tech Commc'ns, Inc. v. L.A. Cellular Tel. Co., 20 Cal. 4th 163, 166 (1999) (“Ultimately, any finding of unfairness to competitors under Bus. & Prof. Code, § 17200, must be tethered to some legislatively declared policy or proof of some actual or threatened effect on competition, resulting in adoption of the following test.”).

[352] 2 ALFRED HITCHCOCK, HITCHCOCK ON HITCHCOCK: SELECTED WRITINGS AND INTERVIEWS 52 (Sidney Gottlieb ed., 1st ed. 2015).

Plagiarism in the strict sense is an ethical or academic concept:[353] using someone else’s idea or expression of an idea without giving that person credit.[354] Copyright infringement may arise from the unauthorized use of another’s expression of an idea, even when attribution is given.[355]

Especially in academia and journalism, plagiarism can end careers,[356] but the discipline comes predominantly from norms and reputational sanctions, not lawsuits.[357] That said, plagiarism bears some resemblance to a combination of copyright and trademark concerns: it involves copying the expression of an idea (copyright issue) and misattributing the authorial “source” or passing off someone’s work as one’s own (a trademark/false designation issue).[358] But outside discrete contexts, like academic honor codes or publisher policies,[359] the creation of new works in another’s style is generally perceived as lawful.[360]

---

[353] Regarding plagiarism, Frye distinguishes between copying and deception of authorship, and only the latter he qualifies as wrongdoing, especially in the case of “sub rosa plagiarism,” open secrets in the academic community where senior scholars use information and ideas shared with them in confidence by junior scholars as the basis for their own work without providing credit. Brian L. Frye, *Plagiarize This Paper*, 60 IDEA 294, 323 (2020).

[354] RICHARD A. POSNER, THE LITTLE BOOK OF PLAGIARISM 106 (1st ed. 2007) (“Plagiarism is a species of intellectual fraud. It consists of unauthorized copying that the copier claims (whether explicitly or implicitly, and whether deliberately or carelessly) is original with him and the claim causes the copier's audience to behave otherwise than it would if it knew the truth.”).

[355] *Id*. at 17 (“The law does not excuse copyright infringement, no matter how fulsome the infringer’s acknowledgment of his copying.”).

[356] *See* Brian L. Frye, *Aspirational Attribution: A Response to Lemley & Ouellette, Plagiarism, Copyright, and AI*, U. CHI. REV. ONLINE 1 (Feb. 20, 2026), https://lawreview.uchicago.edu/online-archive/aspirational-attribution-response-lemley-ouellette-plagiarism-copyright-and-ai [https://perma.cc/U5DL-GN9P].

[357] POSNER, *supra* note 354, at 35–36 (“By far the most common punishments for plagiarism outside the school setting have nothing to do with law. They are disgrace, humiliation, ostracism, and other shaming penalties imposed by public opinion on people who violate social norms whether or not they are legal norms.”).

[358] 15 U.S.C. § 1125(a).

U.K. law also recognizes a right to prevent false attribution, protecting individuals from having their names affixed to works they did not create.[361] As the mirror image of plagiarism—where one claims credit for another’s work—false attribution confers credit upon one who produced none.[362]

In the context of surrogate-style, one could imagine a scenario of implied false attribution: if AI-generated art is sufficiently in artist X’s signature-style that the public assumes it is made by artist X, could artist X have a claim to stop that misattribution?

Thus, the U.K. right against false attribution allows an author to contest assertions or implications that a work is theirs,[363] but it may not address mere public confusion—an equally serious concern when markets are saturated with surrogate-style works not created by artist X.

Within universities, using someone’s style or unique approach without credit might be frowned upon. But courts have generally drawn a line that ideas and styles are the common heritage.[364] In one notable case, the estate of author

---

[359] POSNER, *supra* note 354, at 34 (While not necessarily illegal in a general sense, plagiarism is punished within specific institutional contexts. For example: academic contexts, students and faculty may face expulsion or formal discipline for violating the implied contractual duty not to plagiarize, and publishers may treat plagiarism as a breach of contract.).

[360] *See* U.S. COPYRIGHT OFF., COPYRIGHT AND ARTIFICIAL INTELLIGENCE PART 1: DIGITAL REPLICAS 56 (July 2024) [hereinafter DIGITAL REPLICAS] (concluding that existing laws address unfair copying of artistic style and, given policy concerns, does not recommend extending federal digital replica protection to style).

[361] Copyright, Designs and Patents Act 1988, c. 48, § 84 (Eng.).

[362] *See Dastar*, 539 U.S. at 23 (“. . . Dastar copied substantially the entire Crusade series, labeled the resulting product with a different name, and marketed it without attribution to Fox, Dastar had committed a ‘bodily appropriation’ of Fox's series, which was sufficient to establish the reverse passing off.”).

[363] Copyright, Designs and Patents Act 1988, c. 48, § 84 (Eng.).

[364] For Plato, ideas are acts of recollection from the eternal realm of Forms, thereby excluding the possibility of originality. *See* John M. Cooper ed., *Plato, Meno 81b–e, in* PLATO: COMPLETE WORKS 870, 880–81 (G.M.A. Grube trans., Hackett Publ’g Co. 1997) (describing learning as recollection of knowledge previously possessed by the immortal soul: “As the soul is immortal, has been born often, and has seen all things here and in the underworld, there is nothing which it has not learned; so it is in no way surprising that it can

J.D. Salinger tried to stop a novelist from writing a sequel that mimicked Salinger’s style and continued his character’s story.[365] Although *Salinger v. Colting*, concerning “60 Years Later: Coming Through the Rye,” settled before judgment, it crystallized the boundary between infringing appropriation of style or characters and unprotectable inspiration.[366]

In the absence of a legal remedy for surrogate-style, the recourse is essentially either naming and shaming or a market correction. In the end, treating plagiarism as a legal category collides with the foundational United States principle that copying is not unlawful in the absence of specific legal protection.[367] There is no general law against copying or against being unoriginal; one must rely on specific IP statutes. Thus, plagiarism is left to societal norms.

If one believes surrogate-style generation should be curtailed, one needs to either stretch an existing IP law or create a new one; merely calling it plagiarism does not trigger liability. However, what plagiarism can do is inform the discussion. One of the biggest grievances of artists like Rutkowski is not just that AI mimics their signature-style, but that it does so without consent, credit or compensation.[368]

## G. Self-Regulation and Self-Protection

Some commercial AI art tools implement policy-level restrictions on artist-style prompts. Midjourney, followed by Gemini, and Meta were considered as

---

recollect the things it knew before, both about virtue and other things.”); *see also* Friedmann, *Creation and Generation, supra* note 39, at 67 (interpreting Plato’s doctrine of recollection to mean that one does not learn or create something wholly new but recollects what the soul already knew in the world of Forms).

[365] Salinger v. Colting, 607 F.3d 68, 72 (2d Cir. 2010).

[366] *See* Nielsen, *supra* note 173, at 1044.

[367] *Dastar*, 539 U.S. at 33 (“In general, unless an intellectual property right such as a patent or copyright protects an item, it will be subject to copying.”) (quoting TrafFix Devices v. Marketing Displays, 532 U.S. 23, 29 (2001)); Bonito Boats, Inc. v. Thunder Craft Boats, Inc., 489 U.S. 141, 153 (1989) (“The injunction against copying of an unpatented article, freely available to the public, impermissibly “interfere[d] with the federal policy, found in Art. I, § 8, cl. 8, of the Constitution and in the implementing federal statutes, of allowing free access to copy whatever the federal patent and copyright laws leave in the public domain.”) (quoting Compco Corp. v. Day–Brite Lighting, Inc., 376 U.S. 234, 237 (1964)).

[368] *Consent Credit Compensation: The Legal Literacy Campaign, supra* note 204.

least safe. OpenAI’s DALL.E,[369] Adobe Firefly, and TESS were considered as safe.[370] Many image generators block direct generation “in the style of living artists.” Firefly prohibits naming artists or stylistic references in prompts, while open systems like Midjourney and Stable Diffusion do not enforce such bans and allow users to generate outputs mimicking named styles.[371]

OpenAI states that its visual art program DALL-E 3 “is designed to decline requests that ask for an image in the style of a living artist.”[372] Sam Altman, CEO of OpenAI, acknowledged that artists whose “valuable data,” namely artistic output, is used to fuel AI deserve compensation.[373] “Do people who create valuable data deserve to have some way that they get compensated for use of it… I think the answer is yes.”[374] Altman suggested that artists should have the ability to opt out of people generating art in their style;[375] and if their style is used, there should be an economic model attached.[376] He analogized the situation to the transition from Napster to Spotify in music, implying that after an initial period of rampant uncompensated copying, a sustainable model, like streaming royalties, can emerge.[377] Altman emphasized that “people have got to get paid,”[378] to incentivize continued creation.[379] These remarks align with proposals herein for opt-out rights and remuneration frameworks.

[369] OpenAI has a portal where creators that post their content online can request OpenAI to not train on their content: “If you want to permanently opt out of your content being used for model improvements, you can make a request here.” *Welcome to OpenAI Privacy Portal*, OPENAI (Apr. 28, 2026), https://privacy.openai.com/policies/en/ [https://perma.cc/ZN68-YL58].

[370] Julia Enthoven, *How 6 AI Image Generators Handle Stylistic Prompts*, TESS (Apr. 22, 2024), https://www.tess.design/blog/how-do-ai-image-generators-handle-potential-copyright-infringement [https://perma.cc/6YJ9-S6DD].

[371] *Id.*

[372] CHRISTOPHER T. ZIRPOLI, CONG. RSCH. SERV., LSB10922, GENERATIVE ARTIFICIAL INTELLIGENCE AND COPYRIGHT LAW 4 (2025).

[373] LEX FRIDMAN, *Sam Altman: OpenAI, GPT-5, Sora, Board Saga, Elon Musk, Ilya, Power & AGI | Lex Fridman Podcast #419* [40:14] (YouTube, March 18, 2024), https://www.youtube.com/watch?v=jvqFAi7vkBc&t=407s [https://perma.cc/472C-RXYL].

[374] *Id.*

[375] *Artist and Creative Content Owner Opt Out*, OPENAI, https://share.hsforms.com/1_OuT5tfFSpic89PqN6r1CQ4sk30 [https://perma.cc/QK4S-9XE2].

[376] LEX FRIDMAN, *supra* note 373, at 40:31.

[377] *Id.* at 40:46.

[378] *Id.* at 40:52.

There are some technological solutions against stylistic imitation. Glaze[380] operates as an individual defensive mechanism, whereas Nightshade[381] functions as a collective, offensive strategy through which artists can inject subtle, imperceptible poisoning perturbations into their images to disrupt the training of models that ingest scraped works without authorization.[382] However, Hanna Foerster and her colleagues have created LightShed,[383] a method that can detect, reverse-engineer and remove these distortions, effectively stripping away the protections and rendering the images usable again for generative AI model training.[384]

## H. Appraisal of Legal and Non-Legal Solutions

Surrogate-style constitutes a form of expressive substitution that existing doctrines address only incompletely. Copyright protects expression embodied in discrete works rather than diffuse stylistic identity, and the indeterminacy of “style” destabilizes both the idea-expression boundary and the operation of merger.[385] Courts have therefore resisted expansive “look and feel” theories as an impermissible enlargement of copyright’s domain.[386]

---

[379] *Id*. at [40:55].

[380] *What Is Glaze?*, GLAZE, https://glaze.cs.uchicago.edu/what-is-glaze.html [https://perma.cc/WF9P-GR2S; Shawn Shan et al., Glaze: Protecting Artists from Style Mimicry by Text-to-Image Models (Feb 8, 2023) (unpublished manuscript), https://arxiv.org/pdf/2302.04222 [https://perma.cc/P95R-KDBK].

[381] *What Is Nightshade*, NIGHTSHADE, https://nightshade.cs.uchicago.edu/whatis.html [https://perma.cc/JTU3-T9U8]; Shawn Shan et al., Nightshade: Prompt-Specific Poisoning Attacks on Text-to-Image Generative Models (Apr. 29, 2024) (unpublished manuscript), https://arxiv.org/pdf/2310.13828 [https://perma.cc/2WQE-XZVY].

[382] Rachel Gardner, *Researchers Say AI Art Protection Tools Still Leave Creators at Risk*, UNIV. OF CAMBRIDGE DEP’T OF COMPUT. SCI. & TECH. (June 24, 2025), https://www.cst.cam.ac.uk/news/researchers-say-ai-art-protection-tools-still-leave-creators-risk [https://perma.cc/MZ5E-YHVG].

[383] Hanna Foerster et al., *LightShed: Defeating Perturbation-Based Image Copyright Protections*, 34TH USENIX SEC. SYMP. 7271 (2025), https://www.usenix.org/conference/usenixsecurity25/presentation/foerster [https://perma.cc/QY3G-ZN2R].

[384] Gardner, *supra* note 382.

Moral rights protection under VARA is likewise narrow,[387] though its temporal limitation to the artist’s lifetime reflects a defensible meritocratic intuition: protection tracks the living author’s personal and reputational stake rather than conferring perpetual control over aesthetic influence.

Trademark law, by contrast, foregrounds consumer perception and accepts that identity may be communicated through nonverbal cues—insights that map closely onto the dynamics of surrogate-style.[388] Dilution by blurring comes closest to capturing the crowding-out effect that arises when signature-styles, thus distinctive styles, are saturated by surrogate outputs.[389] Yet trademark doctrine remains structurally misaligned with the protection of expressive authorship, as it targets market confusion and brand distinctiveness rather than creative substitution.[390]

---

[385] 17 U.S.C. § 102(a) (Copyright protection subsists in original works of authorship); Christopher Buccafusco, *Copyrighting Style*, 72 J. COPYRIGHT SOC’Y 1091, 1111 (2025) (each work represents a “separate and distinct copyright interest” and protection “does not attach to the artist” or a given person); *id.* at 1098 (noting that doctrines like merger and scènes à faire are used alongside the idea/expression distinction to delimit the scope of works, but these are part of a murky doctrinal landscape); *id.* at 1115 (concluding that the idea/expression distinction is “woefully ill-equipped” to handle style because of this inherent duality, which destabilizes the spectrum courts usually use to draw the line between protected and unprotected elements).

[386] *Comput. Assocs. Int’l*, 982 F.2d at 705 (The court declined to follow *Whelan*'s look and feel approach, noting that the doctrine “has fared even more poorly in the academic community, where its standard for distinguishing idea from expression has been widely criticized for being conceptually overbroad.”).

[387] *See* Hughes, *American Moral Rights*, *supra* note 271, at 672 (explaining that the limitation of VARA lies not in the robustness of its protections, but in their narrow scope: § 106A confers moral rights only for “works of visual art,” defined as paintings, photographs, sculptures, drawings, or prints existing as a single copy or in signed editions of no more than 200).

[388] *See* 15 U.S.C. § 1127 (defining a trademark by its function of identifying and distinguishing goods and indicating their source); Qualitex Co. v. Jacobson Prods. Co., 514 U.S. 159, 162–64 (1995) (explaining that trademark law turns on whether a symbol or feature identifies source in the minds of consumers and recognizing that nontraditional features such as color may perform that source-identifying function); Danny Friedmann, *The Bottle Is the Message: Only the Distinctive Survive as 3-D Community Mark*, 63 GRUR INT’L 1195, 1207 (2014) (discussing three-dimensional marks as nonverbal source identifiers); Danny Friedmann, *EU Opens Door for Sound Marks: Will Scent Marks Follow?*, 10 J. INTELL. PROP. L. & PRAC. 931 (2015) (discussing sound and scent as nonvisual signs capable of trademark significance).

Unfair-competition principles and private self-regulation provide only episodic and incomplete constraints. Plagiarism occupies an intermediate conceptual space, combining elements of copyright harm—copying the expression of an idea—with trademark-like misattribution of authorial source. Even so, plagiarism functions primarily as a social and academic norm rather than a comprehensive legal remedy.[391]

Technological countermeasures fare no better, producing a recursive cycle of circumvention and response that fails to stabilize creative markets or meaningfully protect artistic identity.

Taken together, these fragmented responses reveal a structural mismatch between twentieth-century legal categories and twenty-first-century modes of expressive production. The persistence of surrogate-style thus marks not merely a doctrinal gap but a regulatory failure, one that requires a regulatory framework commensurate with the systemic character of expressive substitution.

## V. REGULATED TRAINING

Generative AI systems have been depended on large-scale ingestion of copyrighted works to extract expressive patterns that can later be deployed as market substitutes for human authorship.[392] Current doctrine treats this ingestion as legally neutral so long as no output is substantially similar to a particular work.[393] That framing misidentifies the locus of harm. The legally salient act is not any single output, but the permissionless extraction of authorial identity at scale. A coherent regulatory response must address training—through opt-in or statutory licensing—rather than outputs alone, while preserving doctrinal integrity, avoiding overprotection, and remaining administrable.

---

[389] 15 U.S.C. § 1125(c)(2)(B) (“Dilution by blurring” is “association arising from the similarity between a mark or trade name and a famous mark that impairs the distinctiveness of the famous mark.”); *see also* Frank I. Schechter, *The Rational Basis of Trademark Protection*, 40 HARV. L. REV. 813, 825 (1927) (describing dilution as the “gradual whittling away or dispersion of the identity and hold upon the public mind of the mark or name by its use upon non-competing goods.”).

[390] 15 U.S.C. §§ 1114, 1125(a), (c).

[391] It seems that plagiarism informally succeeds where § 1225(a) of the Lanham Act failed as a device to prevent nonattribution and misattribution of original expression. *Cf.* Hughes, *American Moral Rights*, *supra* note 271, at 699 (“*Dastar* does knock out § 43(a) as a device to prevent nonattribution of owned works, either through a broad reading that § 43(a) *in toto* is ‘not designed to protect originality or creativity’ or a narrow reading that § 43(a) origin is never concerned with the source of creativity and originality embodied in a product or service.”).

## A. Training as a Regulated Use

AI training on copyrighted works should be treated as a regulated use, rather than as categorically fair or categorically infringing. The decisive question is not whether training is expressive, but whether it is authorized.

Where training enables surrogate-style, it should require permission or remuneration. This approach accords with existing legal structures that regulate uses falling between free use and exclusive control. Crucially, this framework does not depend on output-level infringement analysis. It identifies training as the legally relevant act when training functions as extraction rather than analysis.

AI service providers should be subject to evidentiary and transparency obligations concerning training practices and model capabilities. Providers could be required to demonstrate, upon challenge, whether a model was trained on protected works or is capable of reliably reproducing identifiable signature-styles. Such requirements rebalance informational asymmetries while remaining administrable.

### *1. Opt-In Licensing*

An opt-in licensing regime provides a workable institutional mechanism. Authors could authorize training on their works individually or through collective management organizations in exchange for remuneration.[394] Opt-in respects authorial autonomy and avoids the default appropriation characteristic of opt-out systems.[395] It also aligns with personality-based accounts of authorship by recognizing that creators may wish to withhold their expressive identities from algorithmic simulation.

---

[392] *See* Kadrey v. Meta Platforms, Inc., No. 23-cv-03417-VC, slip op. at 3 (N.D. Cal. June 25, 2025) (referring to ingestion of copyrighted works without authorization to train an LLM, that not only might harm the market for those works, but enable the rapid generation of countless other works that compete with the originals, “with a miniscule fraction of the time and creativity it would otherwise take”).

[393] Friedmann, *Copyright Infringement of AI-Generated Output*, *supra* note 58, at 124–128.

[394] Shen, *supra* note 204, at 177–178.

Licensing can be tiered. Training for non-generative analytical purposes may remain freely permitted, while training designed to enable expressive generation—particularly surrogate-style generation—would trigger licensing obligations.

### 2. *Statutory Licensing Plus Opt-Out*

Although an opt-in licensing regime is preferable, a more pragmatic alternative would be a statutory licensing or remuneration scheme, drawing on established mechanisms such as the compulsory license for phonorecords under U.S. copyright law,[396] and the Dutch statutory reprography exception, under which certain reprographic reproductions are permitted subject to payment of remuneration.[397] Adapted to AI training, such a regime could allow authors to opt out. The United Kingdom supplies a useful analogue for that feature: its extended collective licensing framework permits licensing bodies to license works of nonmembers while preserving rightsholders’ ability to opt out.[398]

---

[395] *See supra* Part III.B.

[396] 17 U.S.C. § 115(a)(1)(A), (c)(1), (d)(1)(A) (subjecting the rights to reproduce and distribute phonorecords of nondramatic musical works to compulsory licensing under specified conditions and providing for payment of royalties).

[397] Auteurswet [Copyright Act] arts. 16h(1)–(2), 16l(1), (5) (Neth.) (providing that qualifying reprographic reproductions do not constitute infringement when the prescribed remuneration is paid and requiring that remuneration to be paid to a representative legal entity designated by the Minister, except where the user has agreed to pay the rightsholder directly); Decision of the Minister of Justice of 8 January 2003, No. 5202196/02/6, Netherlands Government Gazette (Stcrt.) 2003, No. 8, p. 11) (designating Stichting Reprorecht (Reprographic Reproduction Rights Foundation) as the entity responsible for collecting and distributing the remuneration provided for under Article 16h).

[398] Copyright, Designs and Patents Act 1988, c. 48, § 116B(1)–(4) (UK) (authorizing extended collective licensing and requiring that copyright owners have a right to limit or exclude the grant of licences covering their works); Copyright and Rights in Performances (Extended Collective Licensing) Regulations 2014, SI 2014/2588, reg. 16 (UK) (establishing procedures by which rightsholders may exclude or limit the licensing of their works under an extended collective licensing scheme).

Since the United States is a Berne Union and TRIPs member, a statutory licensing regime governing certain forms of AI training on copyrighted works must be structured to comply with the three-step test, apply to a defined class of uses, and preserve normal market exploitation through remuneration, and avoid unreasonable prejudice to authors’ legitimate interests.[399]

Training a generative model on copyrighted works for the purpose of producing outputs that emulate an identifiable author-specific expressive style during the life of the author could be lawful upon payment of a statutory royalty and compliance with transparency and attribution duties.

Statutory rates would be set by the Copyright Royalty Board (CRB), a three-judge panel within the Library of Congress.[400] Authors, industry participants, and AI service providers may submit economic evidence and negotiate settlements that the CRB may adopt after notice and comment. Absent agreement, the Board determines rates under statutory standards such as the “willing buyer–willing seller” benchmark.[401]

Authors may exclude their works from statutory licensing via registry. License could cover training and style-emulative generation but not verbatim reproduction. Unpaid royalties would lead to statutory damages, and evasion would result in enhanced damages.

Preserving innovation calls for a tiered remedial structure. Remedies may range from targeted injunctive relief against specific style-conditioned outputs to damages calibrated to the scale and intent of extraction.

Registration mechanisms could further streamline administration. Authors who wish to assert protection against surrogate-style could register their signature-styles or opt into licensing pools, reducing uncertainty for creators and developers alike.

[399] *See* Berne Convention for the Protection of Literary and Artistic Works, art. 9(2), Sept. 9, 1886, 828 U.N.T.S. 221; Agreement on Trade-Related Aspects of Intellectual Property Rights, art. 13, Apr. 15, 1994, 1869 U.N.T.S. 299.

[400] 17 U.S.C. § 115(c)(1)(F).

[401] *Id.* § 114(f)(1)(B) (the “willing buyer–willing seller” benchmark requires the CRB to approximate the royalty that rational parties would negotiate in a competitive hypothetical marketplace, thereby simulating fair market value within compulsory licensing regimes).

## B. IMPLICATIONS BEYOND COPYRIGHT

Although grounded in copyright, this framework addresses a broader legal problem: extractive systems that simulate the outputs of human agency while bypassing the conditions that historically justified legal recognition and reward.

Parallel dynamics appear in generative search, where retrieval-augmented synthesis of website content, offered without authorization and designed to prompt users to “skip the links,” diverts traffic from source sites and erodes their advertising revenue, subscriptions, and visibility.[402]

Automated journalism intensifies these extractive dynamics in ways that implicate core democratic functions. When generative systems ingest professional reporting and produce real-time summaries, headlines, or narrative accounts without sustaining the underlying news organizations, they weaken the economic infrastructure that finances investigative reporting, foreign correspondence, and editorial oversight.[403]

AI voice and likeness synthesis illustrates extractive substitution by enabling commercially usable imitations of identifiable performers without consent, attribution, or compensation.[404] Systems trained on recorded speech or audiovisual data can compete directly with the human source while bypassing contractual labor markets and personality-based rights.[405] Scholars therefore situate synthetic replicas at the intersection of copyright, rights of publicity,[406] and dignity-based protections[407] emphasizing risks of autonomy loss and cultural labor displacement.[408]

---

[402] Danny Friedmann, *Great Disappearance Acts—Generative Search and Shadow Banning*, 26 GERMAN L.J. 1211, 1212 (2026).

[403] Lewis et al., *Generative AI and Its Disruptive Challenge to Journalism: An Institutional Analysis*, COMMC’N & CHANGE, June 11, 2025, at 15.

[404] DIGITAL REPLICAS, *supra* note 360, at 1.

[405] *Id*. at 3.

[406] Rothman’s 2018 book foreshadowed the AI era and deals with “digital reanimation,” “synthespians,” (animated digital actors created using a living person’s name, likeness, or voice) and “delebs” (dead celebrities). *See* JENNIFER E. ROTHMAN, THE RIGHT OF PUBLICITY: PRIVACY REIMAGINED FOR A PUBLIC WORLD 175–177 (2018)

[407] DIGITAL REPLICAS, *supra* note 360, at 8, 32.

[408] Eleonora Catena, *AI and Human Autonomy: A Literature Review*, AI & ETHICS, Feb. 1, 2026, at 8 (“On the one hand, AI can negatively interfere with decision-making, critical thinking, preference formation, personal identity, and

> “The true art of the future will not be a logical continuation of present-day art, but will arise on an entirely different, new foundation, and will have nothing in common with the premises and ideals that the privileged class imposes on art.”
> —Leo Tolstoy, 1904[409]

## VI. CONCLUSION

Copyright doctrine struggles to respond to surrogate-style because it frames the problem incorrectly. The prevailing inquiry being whether a particular output is substantially similar to a particular work misidentifies the locus of harm. Surrogate-style does not operate at the level of isolated works. It operates at the level of expressive identity. The legally salient act is therefore not any individual output, but the upstream training practices that enable systematic expressive substitution.

The implications extend beyond copyright. Surrogate-style exemplifies a general legal problem posed by extraction-based technologies: systems that simulate the outputs of human agency while bypassing the conditions that historically justified legal recognition and reward.

Generative AI does not require abandoning copyright’s limits or inventing new monopolies. It requires recognizing that expressive substitution at scale differs categorically from human imitation. Regulating training as extraction preserves incentives for signature-style while reestablishing the bond between creative authorship and economic value.

---

behaviour . . . On the other, AI can support or enhance autonomous deliberation and decision-making by improving decisional competencies and favouring authentic choices.”); BERG ET AL., GENERATIVE AI AND THE MEDIA AND CULTURE INDUSTRY 4 (Int’l Lab. Org. 2025), https://www.ilo.org/sites/default/files/2025-02/Research%20Brief%20Media%20and%20AI%20thematic%20English.pdf [https://perma.cc/72YG-7P2U] (“The ability of GenAI to produce written, audio and video content in response to simple prompts has raised growing concerns over employment within the media and culture sector.”).

[409] LEO TOLSTOY, WHAT IS ART? AND ESSAYS ON ART ch. XIX (Aylmer Maude trans., Funk & Wagnals Co. 1904).